\documentclass[11pt, a4paper]{article}
\usepackage[english]{babel}
\usepackage{amsmath,amssymb,xcolor,amsthm,a4wide}
\usepackage{authblk}
\usepackage{booktabs}

\usepackage{graphicx}
\usepackage{appendix}

\newcommand{\half}{\frac{1}{2}}
\newcommand{\bcd}{\boldsymbol{\Delta}}
\newcommand{\Ncell}{\mathbf{N}_c}

\newcommand{\Vcell}{\delta \mathbf{V}}
\newcommand{\vflux}{\boldsymbol{F}}
\newcommand{\tf}{t_f}

\newcommand{\Fcg}{\mathcal{F}^{cg}}
\newcommand{\Xcg}{\mathbf{X}^{cg}}
\newcommand{\mucg}{\mu^{cg}}
\newcommand{\rhocg}{\rho^{cg}}
\newcommand{\Vcg}{V^{cg}}

\newcommand{\MarginPar}[1]{\marginpar{%
\vskip-\baselineskip 
\raggedleft\tiny\sffamily
\hrule\smallskip{\color{red}#1}\par\smallskip\hrule}}
\newcommand{\commentout}[1]{}

\newcommand{\ADj}[1]{{\color{red}A: #1}}

\newcommand{\bsk}{\mathbf{k}}

\usepackage{soul} 

\title{Pattern formation for weakly interacting particles in three dimensions}

\author[1]{Ana Djurdjevac}
\author[2]{John Bell}

\affil[1]{University of Oxford, Mathematical Institute, Oxford, UK}
\affil[2]{Lawrence Berkeley National Laboratory, Berkeley, California, 94720, USA}

\begin{document}

\maketitle

\begin{abstract}
Weakly interacting particles in the overdamped limit can form clusters of particles even when the interaction potential is everywhere repulsive. In two dimensions, it is well known that these clusters have a hexagonal symmetry. Here, we examine the structure formed by clusters in three dimensions.  Our results are based on simulations using a regularized Dean-Kawasaki equation with a soft-core GEM-3 potential.  We show that in three dimensions well below the critical diffusion coefficient, the clusters form an amorphous glassy structure.  We then investigate the behavior of the system near the critical diffusion coefficient.  Our simulations show  hysteresis associated with a subcritical bifurcation as was seen in two dimensions. We observe a variety of structures, ranging from disordered configurations to polycrystals and single crystals.  We use several structural order parameters from soft matter physics, computational condensed matter physics and atomistic materials science to categorize the different structures. We also show that noise induces nucleation above the deterministic stability limit.  Finally, we develop a coarse-grained model for the evolution of cluster positions and masses that reproduces the full Dean–Kawasaki dynamics in most of the cases studied.
\end{abstract}


\section*{Introduction}

The collective behavior  of interacting random walkers plays a central role in diverse fields, from   physics and biology to   social dynamics. See, for example, \cite{Illien_2025,Duran-Olivencia_2017,Chavanis2010,Gelimson2015,Helfmann2021,DjurdjevacConrad2022} and the references cited therein. Beyond their relevance to specific applications, such systems have also attracted considerable  attention in the statistical physics and applied mathematics communities, where their fundamental properties have been investigated \cite{silvano2025impact,gerber2025formation}.

A  microscopic description of weakly interacting particle systems is given by
overdamped Langevin dynamics,
\begin{equation}
    dX_t^i = 
    -\frac{1}{N}\sum_{j=1}^N \nabla V(X_t^i-X_t^j) dt + \sqrt{2 D}dB^i_t \;\;\;\;\mathrm{for} \;\;\;\; i = 1,\dots,N
\end{equation}
where $N$ is the number of particles, $V$ denotes the interaction potential, $D>0$ is the diffusion coefficient and $B_t^i$ are independent Brownian motions. The associated normalized empirical density is formally governed by the Dean--Kawasaki equation \cite{dean_langevin_1996,kawasaki1994stochastic},
\begin{equation}
    d\rho = D\nabla^2 \rho dt + \nabla \cdot (\rho \nabla (\rho * V)) dt
    + \frac{1}{\sqrt{N}} \nabla \cdot (\sqrt{2 \rho D} \, dW)
    \label{eqn:dk}
\end{equation}
where $W$ denotes vector-valued space-time white noise. The stochastic term accounts for finite-particle fluctuations, which scale as  $N^{-1/2}$. Consequently, in the mean-field limit $N\to \infty$, these fluctuations vanish formally, yielding a deterministic nonlinear Fokker-Planck equation. The Fokker-Planck equation can also be viewed as the $W_2$ gradient flow corresponding to the free energy \cite{Carrillo2003} 
\[
\mathcal{F}[\rho] = D\int \rho(x) \log{\rho(x)}dx + \half\iint \rho(x) V(x-y) \rho(y) \;dxdy.
\]
The Dean--Kawasaki equation  [\ref{eqn:dk}] is highly singular \cite{vonRenesse2019} and requires  regularization, see \cite{djurdjevac2025weak} for a discussion. Even after regularization, the resulting
SPDE still 
poses numerical difficulties, particularly due to the divergence structure of the stochastic forcing. A variety of numerical methods have been developed to address these challenges \cite{cornalba2023dean,CornalbaFischer_interaction,nold2017pseudospectral,ALEXANDER2002,Djurdjevac_hybrid,russo2021finite,damnjanovic2026role,arora2026discontinuous}. 

A wide range of interaction potentials have been considered in the literature. Hegselmann-Krause-type potentials are often used to model  social dynamics \cite{gerber2025formation,garnier2017consensus,djurdjevac_cluster_2026}, while  Wehlitz {\it et al.}
\cite{Schutte} considered a modified Morse potential in the context of biological applications. Another widely studied class is  the generalized exponential model GEM-$\alpha$ potential,
\begin{equation}
V(r) = \epsilon e^{-(r/R)^\alpha}
\label{eq:gema}
\end{equation} 
which has been employed in various settings
\cite{Louis2000MeanfieldFB,delfau2016pattern,jin2025field,silvano2025impact,Lopez2026}. The GEM-$\alpha$ family provides a flexible class of soft-core interaction potentials that remain finite at zero. 
Here, $R$ determines the interaction range, 
 $\epsilon$ controls the interaction strength, with positive and negative values corresponding to repulsive and attractive interactions, respectively, 
 and $\alpha$ controls the shape and steepness of the potential.

The GEM-$\alpha$ potential with $\alpha>2$ belongs to the $Q^{\pm}$ class of bounded repulsive potentials, whose Fourier transform takes negative values. Rather than melting at high density, such particles form cluster crystals, in which many overlapping particles occupy each lattice site and the lattice spacing is independent of density~\cite{Likos2001,Mladek2006,Likos2007}. Crystallization from the metastable fluid favors body-centered cubic (bcc) cluster crystals~\cite{Leitold2016,Alexander1978}, but arrested cluster glasses can also form, in which cluster centers become immobile while particles continue to hop between clusters; these have so far been found in mixtures and polydisperse systems~\cite{Coslovich2012,Miyazaki2016}. Of particular interest in the present work is the study by Delfau {\it et al.} \cite{delfau2016pattern}, who considered the GEM-$\alpha$ potential with $\alpha = 3$ in one and two dimensions.
They found that in the weakly interacting regime, GEM-3 particles cluster when the uniform state becomes linearly unstable, forming hexagonal patterns in two dimensions through a subcritical transition~\cite{delfau2016pattern}.
More recently,  Silvano {\it et al.} \cite{silvano2025impact} investigated  the effects of noise on the same system using  the Dean--Kawasaki equation [\ref{eqn:dk}].
They found that in two dimensions the hexagonal pattern persists in the presence of fluctuations, 
but the noise shifts the critical threshold for pattern formation and reduces the strength of the hysteresis.
Three-dimensional cluster crystals have been characterized at equilibrium and at zero temperature~\cite{deMello2023}, and their nucleation has been studied~\cite{Leitold2016}. How clusters arrange in three dimensions when the uniform state of weakly interacting particles becomes unstable, and whether the outcome is a crystal or a long-lived disordered packing, has not, to our knowledge, been examined.

In this paper, we examine the patterns formed by clusters in three dimensions. 
In the next two sections we first introduce our simulation methodology and review the stability analysis of  Delfau {\it et al.} \cite{delfau2016pattern}. We then show that in three dimensions for conditions similar to~\cite{delfau2016pattern}, clusters form an amorphous glassy structure as opposed to the hexagonal pattern in 2D. 
We next investigate the behavior of the system near the critical diffusion limit. As in two dimensions there is a hysteresis effect characteristic of a subcritical bifurcation. However, we see much richer range of structures.  We use a number of structural order parameters from soft matter physics, computational condensed matter physics and atomistic materials science to categorize the different structures. Finally we introduce a coarse-grained model for the long-time evolution of these types of clusters.

\section{Numerical method}

To model the dynamics of cluster formation, we introduce a finite volume discretization of Eq. [\ref{eqn:dk}]. In three dimensions, we consider a periodic domain of  total volume $\mathbb{V}:=L_xL_yL_z$, discretized using a uniform finite-volume mesh with $I\times J\times K$ cells, where $\Ncell=IJK$ denotes the total number of cells. The mesh spacings are $\Delta x=L_x/I$, $\Delta y=L_y/J$, and $\Delta z=L_z/K$ . We then define the cell centers by 
\begin{align*}
x_{i} =&( i+\frac{1}{2}) \Delta x \;\;\;\;i= 0,...,I-1 \\
y_{j} =&( j+\frac{1}{2}) \Delta y \;\;\;\;j= 0,...,J-1 \\
z_{k} =&( k+\frac{1}{2}) \Delta z \;\;\;\;k= 0,...,K-1.
\end{align*}
We  define the cell $(i,j,k)$ as
\[
C_{i,j,k} = [x_{i-\half},x_{i+\half}] \times  [y_{j-\half},y_{j+\half}]\times  [z_{k-\half},z_{k+\half}]
\]
where $x_{i-\half} = x_i - \frac{\Delta x}{2}$, etc.
and we define $\Vcell = \Delta x \Delta y \Delta z$ to be the volume of a cell.
On this mesh  $\rho^n_{i,j,k}$
represents the average of $\rho$ over $C_{i,j,k}$ at time $t^n$.
The system is advanced in time using the Euler-Maruyama scheme with time step $\Delta t$.

The diffusion term and the stochastic forcing term are discretized using the methodology of \cite{Djurdjevac_hybrid}.
We define the diffusive flux
\[
F_{i+\half,j,k}^{D,x} = D\; \frac{\rho_{i+1,j,k}-\rho_{i,j,k}}{\Delta x}
\]
with $F_{i,j+\half,k}^{D,y}$ and $F_{i,j,k+\half}^{D,z}$ defined analogously.
We also define a stochastic flux
\[
F_{i+1/2,j,k}^{S,x} =\sqrt{\frac{2 D }{N\Delta t \Vcell}} A(\rho_{i+1,j,k}^n,\rho_{i,j,k}^n) Z_{i+\half,j,k}^x
\]
where $Z_{i+\half,j,k}^x$ are independent standard Gaussian random variables with zero mean and unit variance and $A$ is an averaging operator given by
\[
A(\rho_1,\rho_2) =
\frac{ \sqrt{\mathrm{max}(\rho_1,0)} + \sqrt{\mathrm{max}(\rho_2,0)}}{2} \;\;\;.
\]
This discretization introduces a regularization of the noise given by the mesh spacing.
The stochastic fluxes in the $y$ and $z$ are defined analogously.
\commentout{
Here, because $\rho$ appears inside the square root, we
enforce $\rho_{i+1/2,j,k}^n \geq 0$ by setting
\[
\rho_{i+1/2,j,k}^n = \frac{\max (\rho_{i,j,k}^n+\rho_{i+1,j,k}^n, 0)}{2}\;\;.
\]
}

To discretize the convolution term, we first compute $V*\rho$ using a discrete Fourier transform.   
Specifically, 
we compute the FFT of $\rho_{i,j,k} $ to obtain $\hat{\rho}_{k_x,k_y,k_z}$.
These Fourier coefficients are multiplied by the corresponding Fourier coefficients of $V$, which can be precomputed. We obtain $(V*\rho)_{i,j,k}$ by applying the inverse FFT.  
The convolution flux is then defined as
\begin{align*}
  F^{C,x}_{i+\half,j,k} &= \rho^n_{i+\half,j,k} \frac{(V*\rho)^n_{i+1,j,k} -  (V*\rho)^n_{i,j,k}}{\Delta x}  
\end{align*}
where $\rho^n_{i+\half,j,k}= \max{(\half ( \rho^n_{i+1,j,k}+ \rho^n_{i,j,k}),0)}$, with analogous definitions for the other directions. 

We then form the total flux
\[
F_{i+\half,j,k}^x = F_{i+\half,j,k}^{D,x} + F_{i+\half,j,k}^{s,x} + F_{i+\half,j,k}^{C,x}
\]
and approximate $\nabla \cdot \vflux$ by
\begin{align*}
    \nabla_h \cdot \mathbf{F} \equiv \frac{F^{x}_{i+\half,j,k} - F^{x}_{i-\half,j,k}}{\Delta x} &+ 
   \frac{ F^{y}_{i,j+\half,k} - F^{y}_{i,j-\half,k}}{\Delta y} + \\
  \frac{ F^{z}_{i,j,k+\half} - F^{z}_{i,j,k-\half}}{\Delta z}
\end{align*}
where $\vflux = (F^{x},F^{y},F^{z})$.

The time step is selected based on diffusive CFL plus an additional correction when the interaction term becomes stiff, see Supporting Information.

\section{Cluster formation}

Even for purely repulsive interactions, the homogeneous particle distribution can become linearly unstable, leading to the formation of spatial clusters, as demonstrated by Delfau {\it et al.} \cite{delfau2016pattern}. 
Here, we briefly review their analysis.
We consider a perturbation of the form
\begin{equation}
\rho = \rho_0 + \delta \rho \;\;e^{\lambda t + i \bsk \cdot \mathbf{x}}
\label{eq:ansatz}
\end{equation}
where 
\[
\bsk = (kx,ky,kz) = \left(\frac{2\pi \kappa_x}{Lx},\frac{2\pi \kappa_y}{Ly},\frac{2\pi \kappa_z}{Lz}\right )
\]
where $\boldsymbol{\kappa} = (\kappa_x,\kappa_y,\kappa_z)\in\mathbb{Z}^3$.  Here, $\rho_0$ denotes the uniform particle density, which, by normalization, satisfies $\rho_0=1/(L_xL_yL_z)$.

If we substitute Eq. [\ref{eq:ansatz}] into the deterministic Fokker--Planck equation and linearize, we obtain 
\[
\lambda (\bsk)= -|\bsk|^2 \left(D+ \rho_0 \hat{V}(\bsk)  \right ).
\]
We note that, numerically, the factor $-|\bsk|^2$ is replaced by the symbol of the discrete Laplacian; however, for the cases presented here, this leads to only a minor reduction in the growth rate.
The critical diffusion coefficient is then defined byt 
\[
D_c = - \min_{\bsk\neq 0}\;\;\rho_0 \hat{V}(\bsk) \;\;.
\]
For $D\ge D_c$, $\lambda(\mathbf{k}) <0$ for all $\mathbf{k} \neq 0$ and system is linearly stable, whereas for $D < D_c$, it is linearly  unstable. 
The maximum  growth rate is given by $\bsk_c$ that maximizes  $\lambda(\bsk)$. 
The  corresponding wavelength, $2 \pi/|\bsk_c|$,  provides an estimate of the characteristic cluster separation. 

\section{Numerical results}

The analysis above shows that, for clustering to arise through a linear instability of the homogeneous state, the Fourier transform of the interaction potential \(V\) must take negative values for some wavevectors \(\mathbf{k}\). For the GEM-$\alpha$ potential,
$\hat{V}(\bsk)$ takes negative values when $\alpha > 2$.  For the 3D simulations, we set
\[
V(r) = \epsilon e^{-(r/R)^\alpha} \;\; \mathrm{where}\;\;\epsilon = 4509. \;\;R = 0.1\;\;\alpha=3 \;\;\;.
\]
Simulations are performed on domains with $L=1$ using a $128^3$ grid in three dimensions with $N$ chosen so that there are initially 10 particles per cell.
For these parameter values, the critical diffusion coefficient is $D_c = 0.3012$.
The most unstable wavelength, $\Lambda_c$, depends weakly on $D$.
For the range of conditions considered here $\Lambda_c = \frac{2\pi}{|\mathbf{k}_c|} \approx 0.116-0.117$.

\subsection{Structure well-below critical diffusion coefficient}

\begin{figure}[h]
    \centering
    \includegraphics[width=0.3\textwidth]{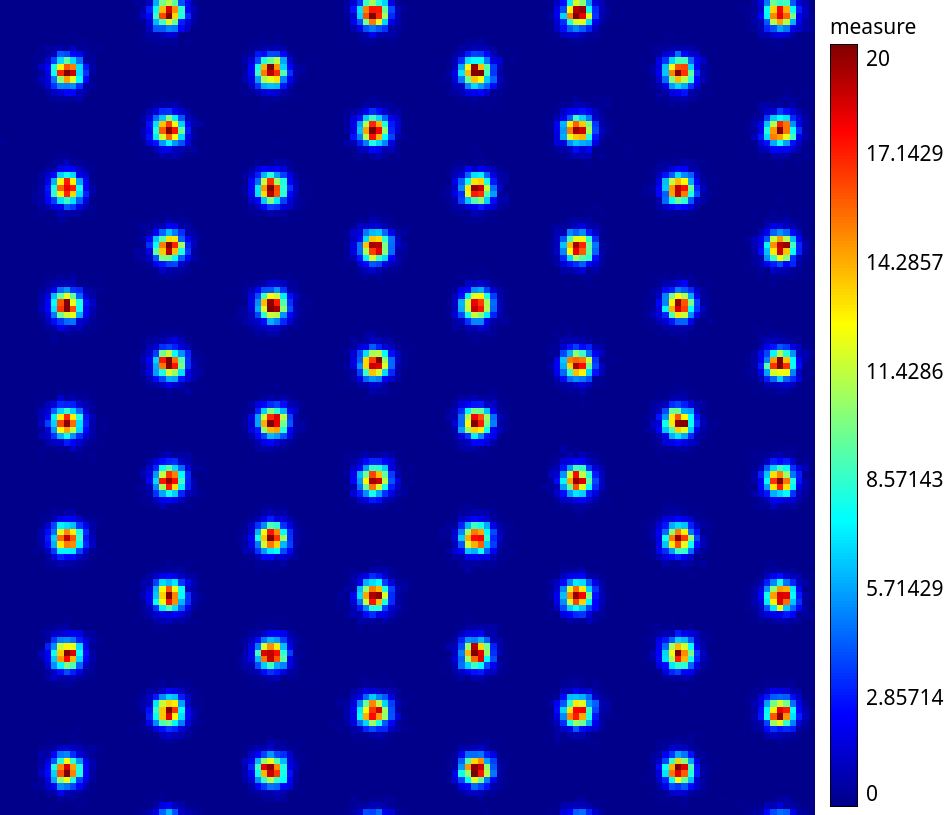}
   \hspace{.3in}\includegraphics[width=0.25\textwidth]{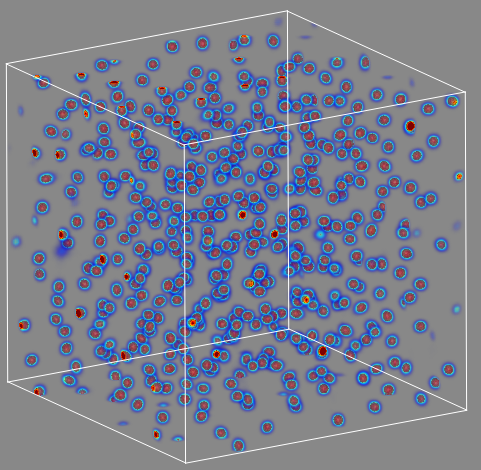}
    \caption{Simulation results for 2D and 3D Dean-Kawasaki simulations with GEM-$3$ potential at $t=0.1$. Maximum values are 23 in 2D and 239 in 3D; however, the range has been reduced to 20 (2D) and 100 (3D) for the images. SI Movie S1 shows an animation of initial cluster formation.}
    \label{fig:space}
\end{figure}

First, we consider a simulation that is the analog of the two dimensional case considered in \cite{delfau2016pattern,silvano2025impact}.
To obtain a comparable 2D case, we set $\epsilon = 666.$ so that the spatial integral of the potential $V$ is the same and simulate on a
$128^2$ grid with 10 particles per cell.
In two dimensions, Delfau {\it et al.} and Silvano {\it et al.} set $D = 0.46$ which is roughly $0.84 D_c$ where $D_c = 0.547$ in two dimensions.  
For 3D we set $D= 0.25$, which is approximately 0.84$D_c$. 
We simulated cases in 2D and 3D from an initially constant $\rho = 1$ to time 0.1. Images from each simulation are shown in Figure \ref{fig:space}.

The 2D simulation has 56 clusters and the 3D simulation has 470, both consistent with the expectation that the number of clusters would be roughly $c/\Lambda^d$ where $c\approx 0.87$ in 2D and $0.7<c\leq 1.0$ in 3D, based on cluster spacing in ideal lattices.  We also note that the intensification into clusters is considerably more intense in 3D with a peak number density more than an order of magnitude higher than in 2D.  This intensification occurs because in 3D, the clusters are formed from particles within a sphere around the point at which the cluster is seeded as opposed to a circle in 2D.  Thus, clusters represent focusing from a geometric region containing more particles, which, for a fixed number of initial particles per cell scales like $(\Lambda_c/\Delta x)^d$.

\begin{figure}[h]
    \centering
\includegraphics[width=0.33\textwidth]{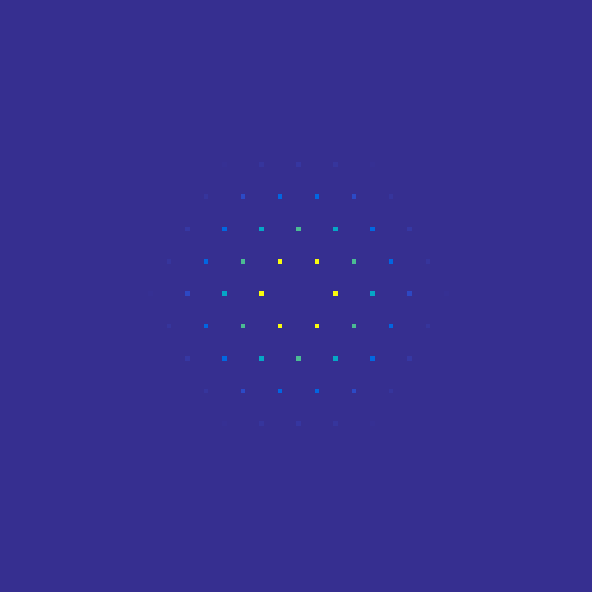}
\includegraphics[width=0.06\textwidth]{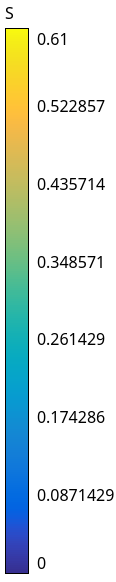}
    \caption{Structure factor for the 2D simulation.}
    \label{fig:sf_2d}
\end{figure}

The other major difference between the 2D and the 3D simulations is that in 2D, the clusters form a regular hexagonal lattice whereas in 3D no type of crystal structure is apparent. 
To obtain a more detailed picture of how mass is distributed in the system, we
look at the instantaneous structure factor, $S(\mathbf k)$ given by
\begin{equation}
  S(\mathbf k) = \mathbb{V} ( \delta \hat{\rho}_\bsk \; \delta \hat{\rho}_\bsk^*)
  \end{equation}
where $\delta \hat{\rho}$ is the Fourier transform of $\delta \rho = \rho -\rho_0$.
\commentout{
\begin{equation}
  S(\mathbf k) = \frac{|\hat n(\mathbf k)|^2}{N_{\mathrm{tot}}}, \qquad
  \hat n(\mathbf k) = \sum_i n_i\,e^{-i\mathbf k\cdot\mathbf x_i}, \qquad \mathbf k\ne0 ,
\end{equation}
\MarginPar{John please fix, $N_{tot},i, x_i$}
where $n_i = \rho_i N \Delta V$  is the number of particles per cell.}
$S(\mathbf k)$ for the 2D simulation is shown in Figure \ref{fig:sf_2d}. 
The image shows concentric distributions of discrete points arranged in a hexagon.
This pattern, referred to as Bragg spots \cite{ChaikinLubensky1995}, is consistent with the hexagonal lattice of clusters observed in Figure \ref{fig:space}. The data also show a greater than 0.999 match to both the local, $\psi_6^\mathrm{loc}$, and global, $\psi_6^\mathrm{glob}$, hexatic bond order parameters discussed in the Supporting Information, further confirming the hexagonal lattice structure.

\begin{figure}[h]
\centering
(a)\includegraphics[width=0.3\textwidth]{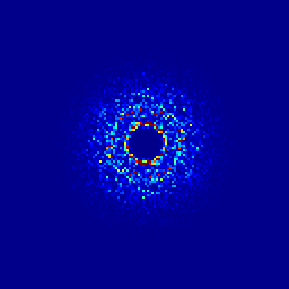}
\includegraphics[width=0.12\textwidth]{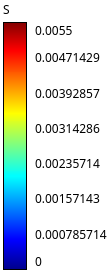}
\hspace{.5in}(b) \includegraphics[width=0.3\textwidth]{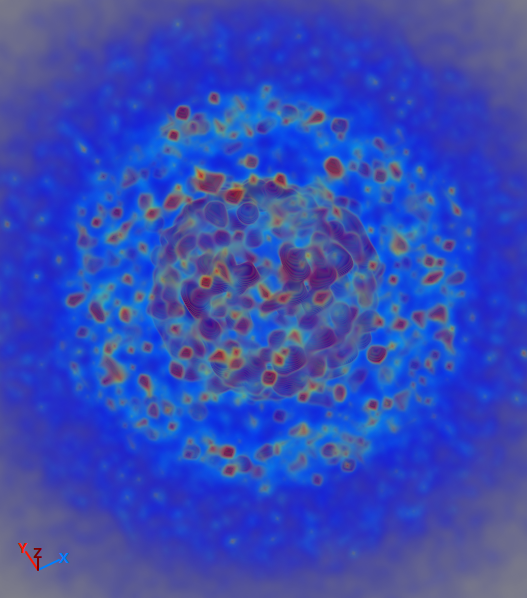}
    \caption{Structure factor for the 3D simulation. The top image (a) is a slice through the center corresponding to $k_z = 0$.  The lower image (b) shows a volume rendering of the central region of $S(\bsk)$. Note that the peak value in $S(\bsk)$ is $1.16\times 10^6$ but for the renderings the peak value was capped at $2 \times 10^5$ to make the images clearer.}
    \label{fig:3d_structure}
\end{figure}

In Figure \ref{fig:3d_structure}, we show the structure factor from the 3D simulation.  The images show that we no longer have distinct points.  Instead we see a more continuous distribution of values with a roughly spherical distribution.  Figure \ref{fig:3d_structure}(b) in particular shows an inner spherical structure to $S(\bsk)$.  These characteristics of the structure factor are indicative of an amorphous pattern with no underlying crystalline structure.

\subsection{Structure near critical diffusion coefficient}

\begin{figure*}[h]
\centering

a) \includegraphics[width=0.2\textwidth]{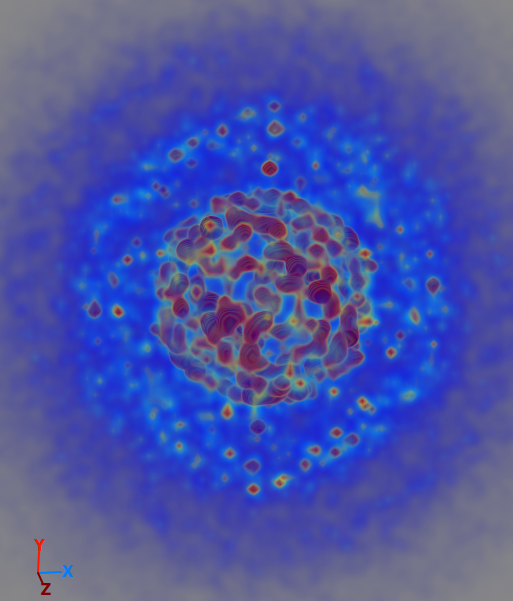}
b) \includegraphics[width=0.2\textwidth]{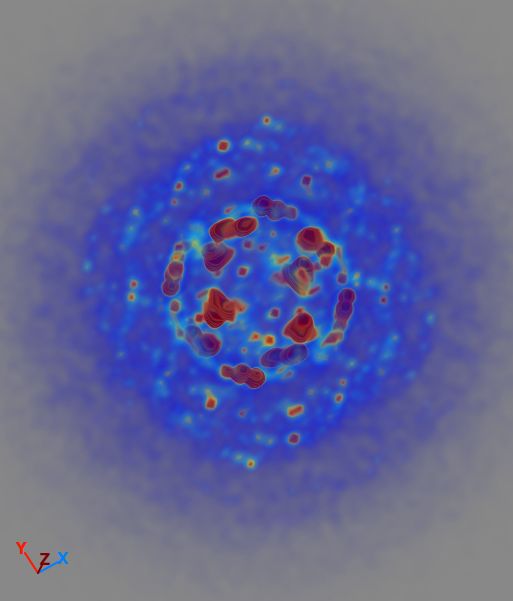}
c) \includegraphics[width=0.2\textwidth]{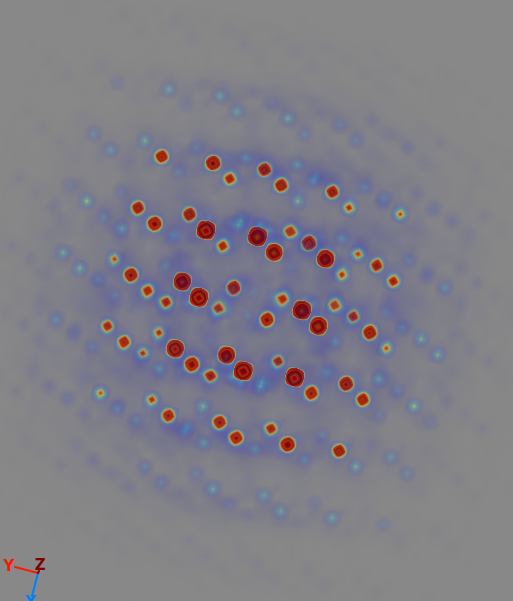}
d) \includegraphics[width=0.2\textwidth]{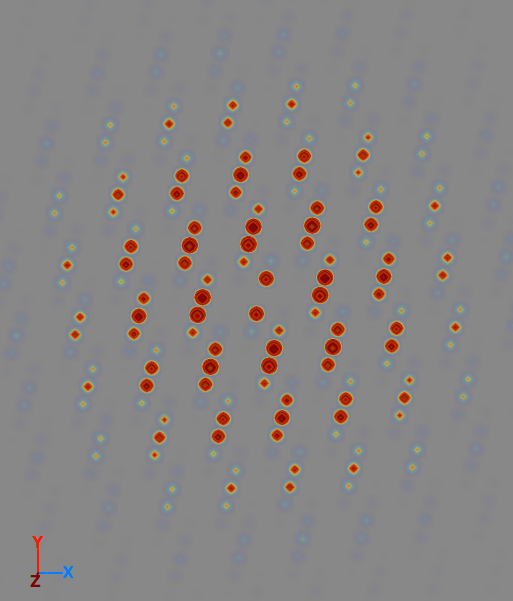}
    \caption{Structure factor for a) Glass, b) Fine polycrystal, c) Coarse polycrystal and d) Single crystal. Images are zoomed into the center of domain and the color scale is compressed to make images clearer.}
    \label{fig:modalities}
\end{figure*}

Following the work in \cite{delfau2016pattern,silvano2025impact}, we now  investigate the behavior of the structures formed by clusters near $D_c$. We first perform several simulations up to time $t=1$ for values of $D$ between $0.28$ and $0.3$.
From these simulations, we identify four distinct types of patterns. The qualitative differences are most clearly visible in the three-dimensional structure factor, as illustrated in Figure \ref{fig:modalities}.
The structure factors show a clear variation in pattern. 
In the glassy pattern, the structure factor is concentrated on a spherical shell, with weaker intensities spread over a broader region. (Here, we use the term glass to refer to patterns with an amorphous structure.)  In the fine-crystal pattern, the intensity begins to concentrate into localized regions along the shell.   The coarse-crystal  starts to show the structure factor concentrated onto localized spots. Finally, the single crystal shows a localized structure analogous to Bragg spots in 2D. 
(In 3D, the Bragg spots form an face-centered (fcc) lattice in reciprocal space, consistent with a bcc arrangement of cluster centers in physical space.)

We would like to develop a more quantitative way of classifying these differences in structure.  We will base our criteria on local and global structure identification tools developed in soft matter physics, condensed matter physics and materials science.
The first step in developing a quantitative classification is to construct a precise definition of a cluster.
We define a cluster as a maximal connected set of cells satisfying $\rho_{ijk}\geq 5\bar{\rho}$, where connectivity is determined by shared faces, taking periodic boundary conditions into account.  (The factor of 5 was chosen to be well above the noise level from the fluctuations; varying this factor made very little change in the results.) For each cluster, we define its location to be the $\rho$-weighted circular mean of the cell centers belonging to the cluster and let $\mathcal{N}$ denote the total number of clusters at a given time.

\begin{figure}[h]
    \centering
\includegraphics[width=0.4\textwidth]{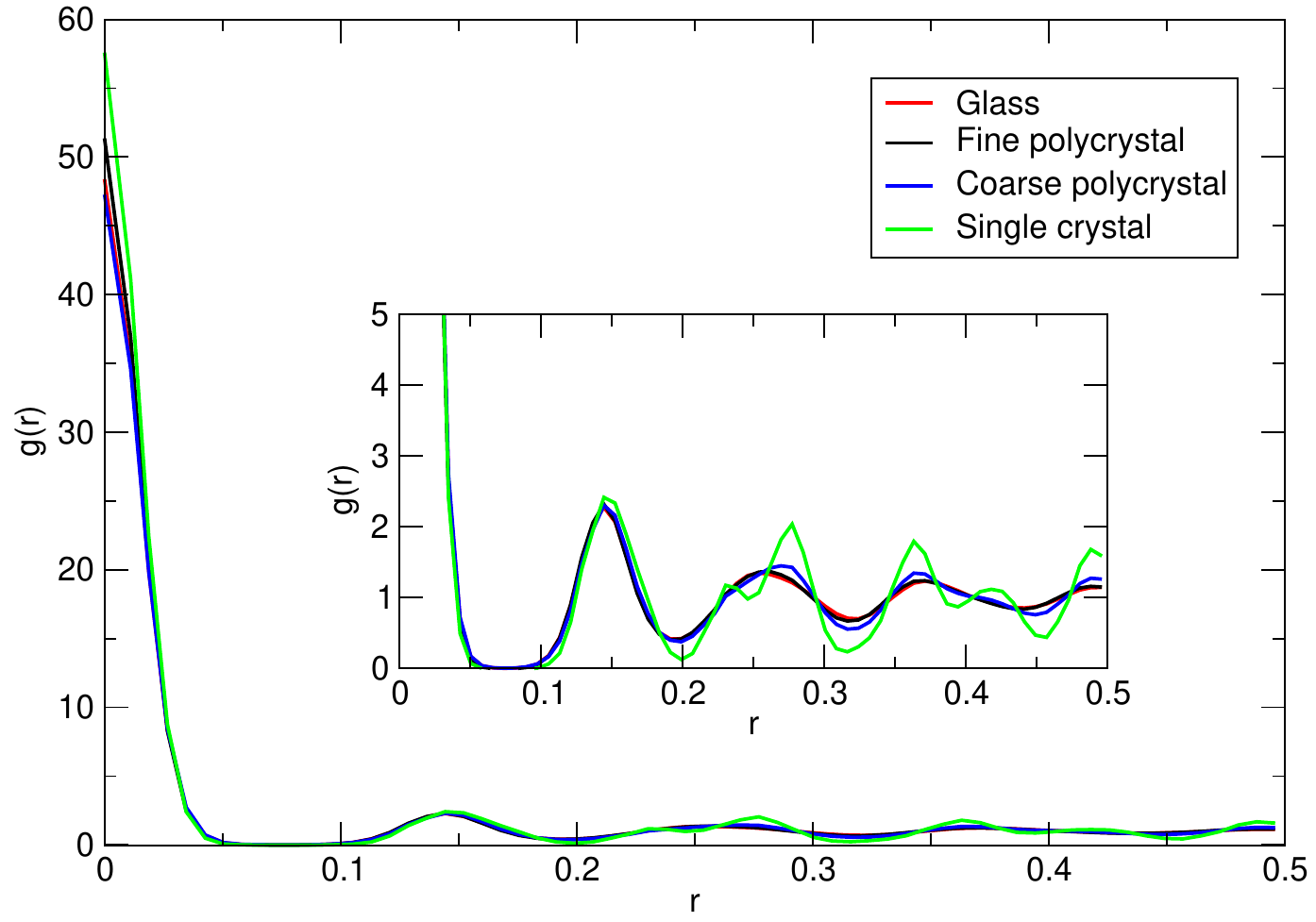}
    \caption{Comparison of radial distribution function for different structures.}
    \label{fig:raddist}
\end{figure}

The main tools we use to examine the bond structure are based on the Steinhardt-Nelson-Ronchetti \cite{Steinhardt1983} bond-order parameters $q_4$ and $q_6$.  For each cluster $i$, we identify its set of nearest neighbors  $N_i$ and  characterize the directions of the bonds connecting it to these neighbors using spherical harmonics.  
More precisely, we expand the associated bond directions for cluster $i$ in spherical harmonics
\[
q_{lm,i} = \frac{1}{|N_i|} \sum_{j \in N_i} Y_{lm}(\vec{r}_{ij}) \;\;\mathrm{for}\;\; m = -l,...,l
\]
where $\vec{r}_{ij}$ is the unit vector in the direction from cluster $i$ to cluster $j$ and  $Y_{lm}$ denotes the standard spherical harmonics evaluated on the unit sphere. 
A key step in defining $q_{lm,i}$ is deciding how many nearest neighbors to include.  To address this choice, we first look at the radial distribution function $g(r)$, computed from $\rho$  (see Supporting Information for the algorithm used to compute $g(r)$.)  Figure \ref{fig:raddist} shows $g(r)$ for each of the examples in Figure \ref{fig:modalities}.
Standard practice for defining Steinhardt bond-order parameters
 is to include all neighboring clusters inside the second minimum of $g(r)$, which occurs at $r=0.20$.  For the most well-ordered configuration, which exhibits a bcc structure, this includes 14 neighbors. Indeed, in a perfect bcc crystal, there are 8 neighbors at $r=0.144$ and 6 at $r=0.167$. Choosing only 12 nearest neighbors would therefore cut through the second shell, arbitrarily including 4 of the 6 nearly equidistant neighbors, with the selection determined by small variations in their positions. We therefore define $N_i$ to consist of the 14 nearest neighbors of cluster $i$ throughout our analysis.

Once we have computed the $q_{lm,i}$, we can then compute local and global averages of the bond-order parameters, $q_6$ \cite{tenWold_etal,tenWolde1996} and $Q_6$ \cite{Steinhardt1983}, respectively; a measure of the coherence between the environment of clusters $i$
and $j$, $d_6(i,j)$ \cite{tenWold_etal,tenWolde1996}; and an intermediate-range bond-orientation correlation, $\bar{g}_6$.
In addition to these measures, we use a greedy algorithm to define grains, which we order by the number of clusters they contain, $|\mathcal{G}_1|\geq|\mathcal{G}_2|\geq\dots$.   We also apply adaptive common neighbor analysis (a-CNA) \cite{Stukowski2012,Larsen2020} which classifies the local environment of each cluster as fcc, hcp, bcc, icosahedral, or other by comparing the bond topology of its neighbors with that of ideal structures, using a cluster-specific neighbor cutoff. 
A final diagnostic is the structure factor concentration (SFC), defined to be the fraction of structure-factor intensity in the peak shell carried by its 12 brightest Fourier modes.  For an ideal bcc crystal, the first reciprocal-lattice shell contains exactly 12 Bragg spots, so the SFC approaches 1 when the intensity is concentrated in these modes.
Details of these different measures are provided in the Supporting Information.
Using these measures, we can now provide explicit criteria for classifying the different patterns, which are given in Table \ref{tab:classes}.
\begin{table}[h]
\centering
\begin{tabular}{l l}
\toprule
Class & Definition  \\
\midrule
glass (G) & $\bar g_6 < 0.08$ and $|\mathcal{G}_1| < 0.2$  \\
fine polycrystal (F) & not glass, $|\mathcal{G}_1| < 0.5$  \\
coarse polycrystal (C) & $|\mathcal{G}_1| \ge 0.5$, not single  \\
single crystal (S) & SFC $\ge 0.99$, $Q_6 \ge 0.48$, a-CNA bcc $\ge 99\%$  \\
\bottomrule
\end{tabular}
\caption{Definition of pattern classes. Structures where $0.4 \leq |\mathcal{G}_1| \leq 0.6$ are considered borderline between fine and coarse.}
\label{tab:classes}
\end{table}

We want to use these criteria to examine the types of patterns that arise when $D$ is near $D_c$.  Simulations are performed on a $128^3$ grid up to time $t=1$.  We say that a simulation is structurally frozen if, during the last 0.2 in time, the structure is not a single crystal, $Q_6$ changes by less than $0.01$,  and SFC changes by less than $0.02$.  Simulations that are neither a single crystal nor structurally frozen are referred to as ripening.  We also separately monitor the change in the number of clusters, $\Delta \mathcal{N}$, as a function of time by checking for a persistent change over a $0.02$ time interval. 

We performed five simulations at $D=0.280$, all of which remained  glasses and were structurally frozen at $t=1$.
We then performed 8 simulations with different random seeds for $D=0.284,\,0.288,\,0.290,\dots,0.298,\,0.300$.
We define a formation time, $t_f$, to be the first time that more than 300 clusters are detected. We note that $\tf$ shows little variation for fixed $D$ and increases monotonically with $D$ from $0.058$ at $D=0.284$ to $0.16$ at $D=0.300$. This is consistent with the decrease in the maximum linear growth rate $\lambda(\mathbf{k}_c)$ as $D$ approaches $D_c$. 

By $t_f+0.02$ the number of cluster  has reached a plateau and {the rapid change in cluster mass has stabilized. In Figure \ref{fig:trends} we show the distribution of structures at $t_f+0.02$ and at $t=1$. Since the single-crystal configurations were observed to be stable, simulations were stopped once they reached that state.
\begin{figure}[h]
    \centering
\includegraphics[width=0.75\textwidth]{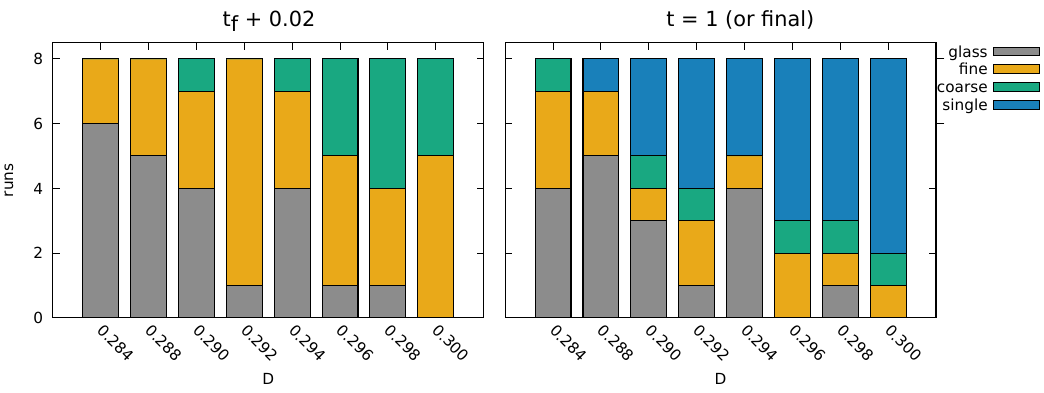}
    \caption{Distribution of structures versus $D$ at $t=t_f+0.02$ and $t=1$.}
    \label{fig:trends}
\end{figure}
The figure shows that there is considerable variability in the initial patterns for a given $D$.
Although we do not have enough data to make precise statistical statements, the data indicates that as $D$ gets closer to $D_c$ the likelihood of initially forming a glass decreases and the likelihood of forming a coarse polycrystal increases.   
The greater frequency of glassy structures at lower $D$ may be explained by the larger number of unstable Fourier modes, i.e., wavevectors $\mathbf{k}$ for which $\lambda(\mathbf{k})>0$, which can lead to competition between different spatial patterns. 
In Table \ref{tab:transitions}, we show how the different classes evolve over time.
\begin{table}[h]
\centering
\begin{tabular}{l | rrrr|rrrr}
\toprule
Class at $\tf+0.02$ & \multicolumn{4}{c} {$t=1$} & \multicolumn{4}{c} {$t_\mathrm{final}$} \\
&  G & F & C & S & G & F & C & S \\
\midrule
Glass (22) & 18 & 3 & 0 & 1 & 18 & 2 & 0 & 2\\
Fine (30) & 0 & 10 & 5 & 15 & 0 & 8 & 2 & 20\\
Coarse (12) & 0 & 0 & 1 & 11  & 0 & 0 & 1 & 11\\
\bottomrule
\end{tabular}
\caption{Evolution of classes over time categorized by their class at $\tf+0.02$. Simulations that were ripening at $t=1$ we continued to a final time given by either $t=2$ or until they formed a single crystal.  }
\label{tab:transitions}
\end{table}
This behavior can be directly related to how disordered the system is after the clusters have fully formed.  In Figure \ref{fig:final_vs_initial}, we show the location of each simulation in the $Q_6$ - SFC plane at $\tf+0.02$, colored by their class at $t=1$.
Glasses, which have low $Q_6$ and SFC at $\tf+0.02$, tend to remain glasses, whereas polycrystals with higher initial $Q_6$ and SFC have, for the most part, became single crystals. More variability in outcome is observed for intermediate levels of initial disorder.  Simulations that were ripening at $t=1$ we continued to $t=2$. For these continuations, four of the coarse polycrystals at $t=1$ that were originally fine polycrystals evolved to a single crystal. In addition, one of the fine polycrystals at $t=1$ evolved to a single crystal and one fine polycrystal coarsened.
\begin{figure}[h]
    \centering
\includegraphics[width=0.75\textwidth]{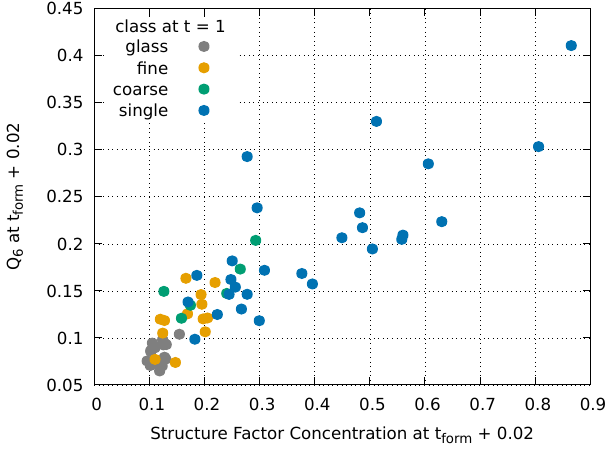}
    \caption{Structures at $t=1$ given $Q_6$ and SFC at $\tf +0.02$.}
    \label{fig:final_vs_initial}
\end{figure}

To characterize the evolution of the system in time, we look at the free energy, $\mathcal{F}$ as a function of time.  The deterministic dynamics here is the $W_2$ gradient flow of the free energy.  Without noise, $\mathcal{F}$ is always non-increasing.
In Figure \ref{fig:tfe} we show $\mathcal{F}$ as a function of time for all of the simulations.  Here we have shifted time by $\tf$ and shifted the free energy by $\mathcal{F}_x(D)$, the free energy of the ideal crystal, which is a function of $D$.
With these shifts, the initial phase of cluster formation is essentially the same across all simulations. Similarly, for runs that do not form a single crystal, all simulations show a similar pattern.  As seen in the highlighted simulations,
the basic difference for non single-crystal simulations is that for more disordered systems, the free energy is slightly higher.
For simulations that form a single crystal, we observe substantial variability in the crystallization time. In approximately two-thirds of these simulations, crystallization occurs through a rapid and smooth transition. In the remaining cases, the process can be slower, with intermittent periods of rapid change. The simulations at $D=0.290$ and $D=0.300$ highlighted in the figure illustrate slower and more irregular crystallization, respectively.
\begin{figure}[h]
    \centering

\includegraphics[width=0.75\textwidth]{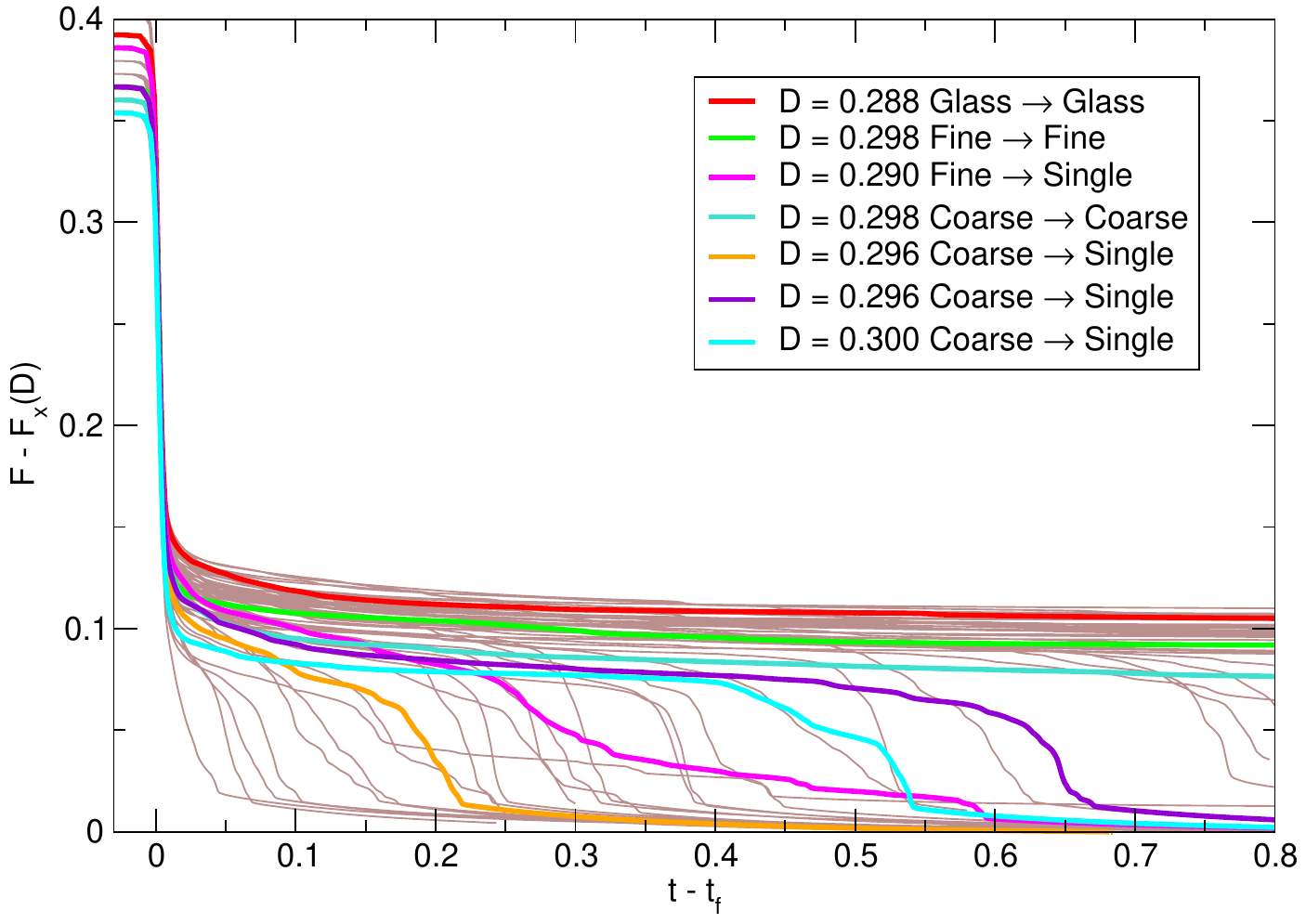}
    \caption{$\mathcal{F} - \mathcal{F}_x(D)$ vs $t-\tf$ for all 64 simulations.}
    \label{fig:tfe}
\end{figure}

To obtain a more detailed picture of the crystallization process, we identified six cases where a single crystal forms.  A zoomed in image of the free
energy for these cases is shown in Figure \ref{fig:anneal}, where we shift time by the time when the crystal forms, $t_x$, defined as the first time at which both $Q_6\geq 0.48$ and $\mathrm{SFC}\geq 0.99$.  
In Figure \ref{fig:anneal_measure} we show how $Q_6, q_6 $ and $\mathcal{N}$ evolve during the crystallization process.  Five of the cases are more typical crystallization scenarios and the  shifting time essentially collapses them onto a single curve.  For these cases, $Q_6$ shows a modest
rate of increase before reaching the final stage of crystallization in which it rapidly increases from somewhere in the $0.22-0.32$ range to $0.51$, the final value for the crystal.  The value of $q_6$, reflecting the local order, remains relatively  flat until the rapid crystallization transition, during which it also reaches $0.51$. The number of clusters decreases modestly, reaching a final value of $444$.
The other case, $D=0.300$, shows four distinct segments in the crystallization process. As discussed above, the behavior here can be linked back to its structure after the clusters formed.  This simulation at $\tf+0.02$ was classified as a fine polycrystal with $Q_6 = 0.18$ and $|\mathcal{G}_1| = 0.49$.  However, 
 its SFC was $0.50$, where it is typically $0.2-0.3$  for fine polycrystals. After a long period with no cluster loss and $Q_6$ gradually increasing, at around $t-t_x = -0.17$ we see a sharp increase in $Q_6$ coupled with the rapid loss of 20 clusters.
Detailed examination of the cluster evolution shows that these clusters are lost when two clusters are being pushed toward the same lattice site in the crystal, leading to their merger.
Finally, note also that, in all cases, the free energy continues to slowly relax after the single crystal has formed. This process reflects the slow equalization of cluster masses.
\begin{figure}[h]
    \centering
\includegraphics[width=0.75\textwidth]{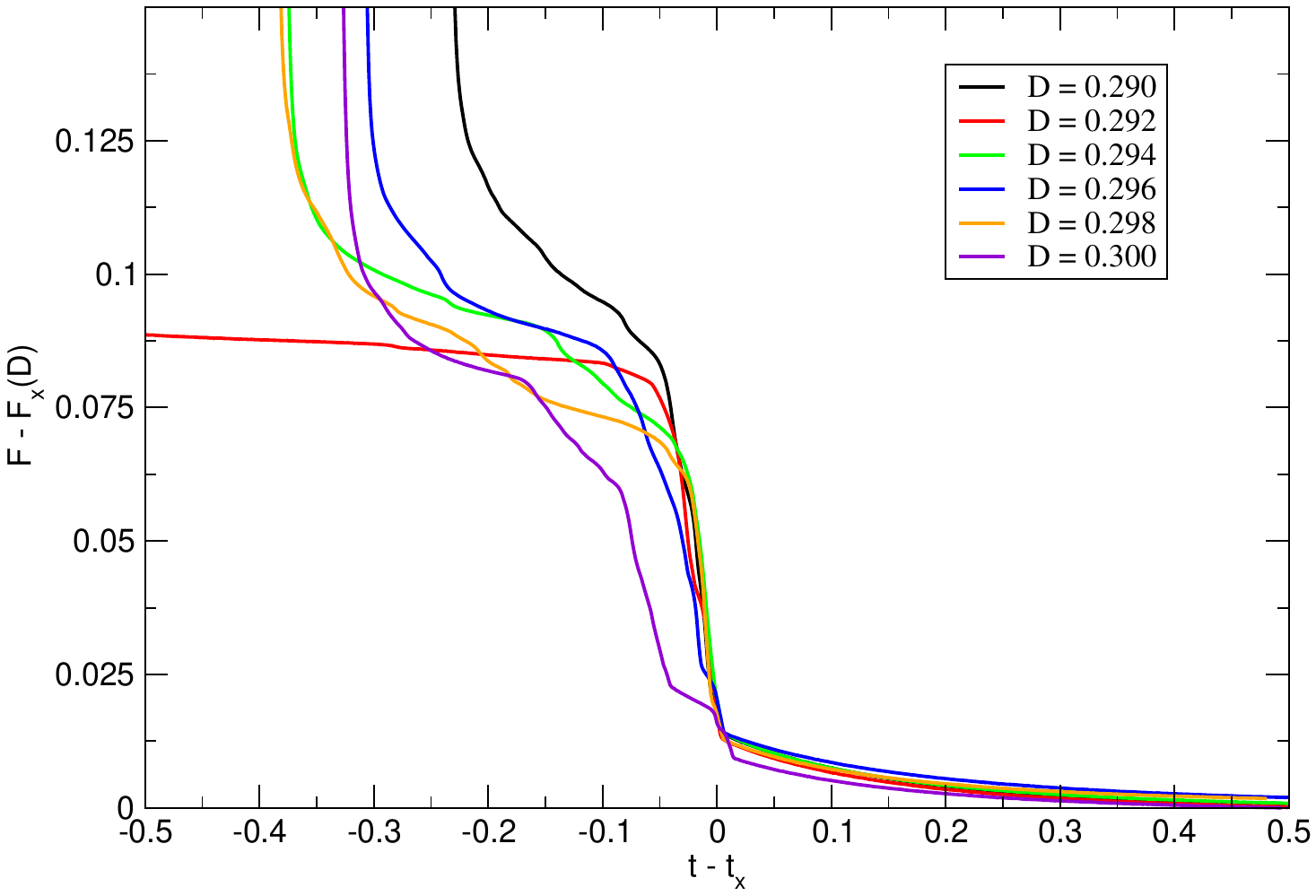}
    \caption{$\mathcal{F} - \mathcal{F}_x(D)$ vs $t-t_x$. }
    \label{fig:anneal}
\end{figure}

\begin{figure}[h]
    \centering
\includegraphics[width=0.75\textwidth]{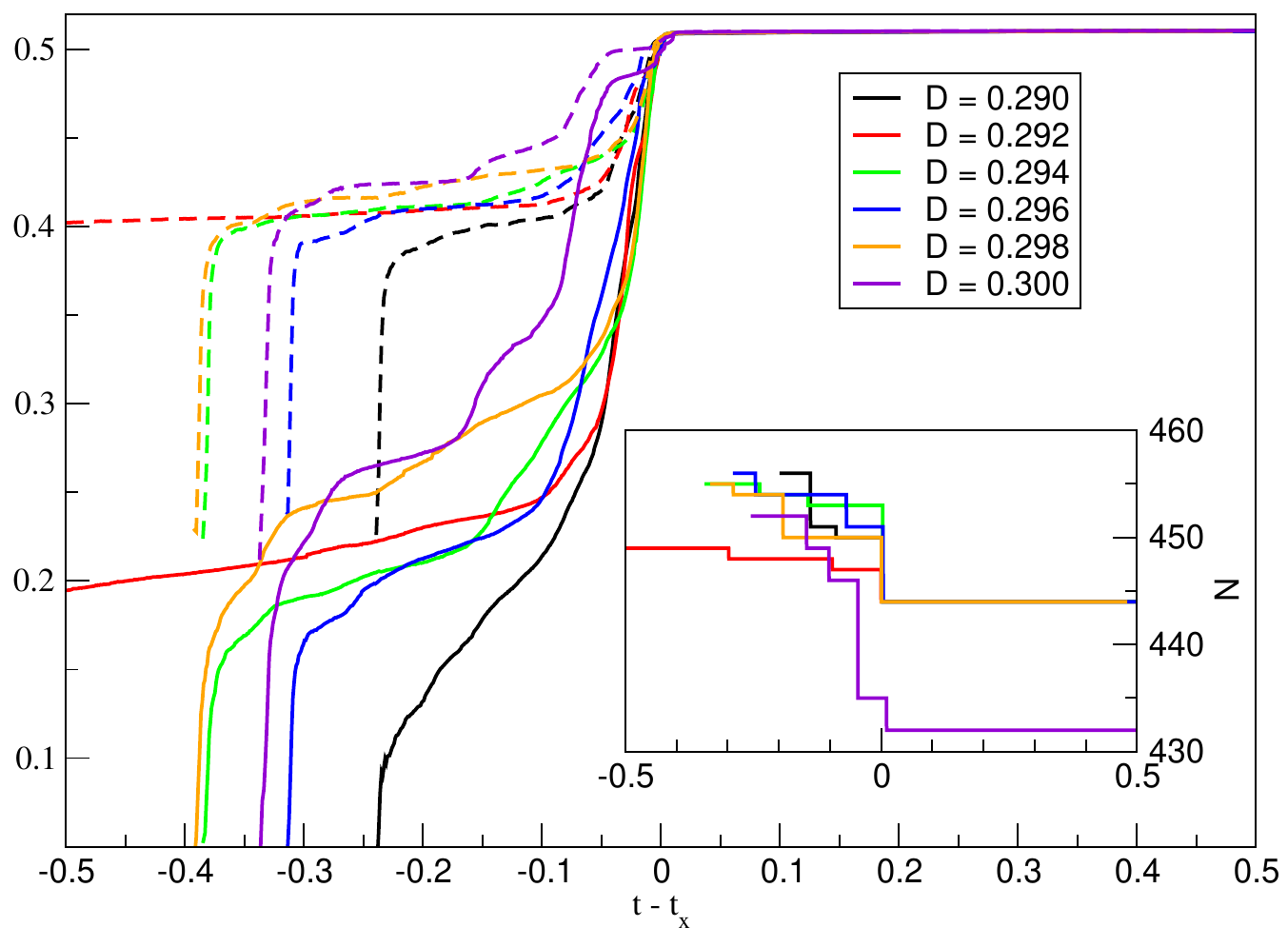}
    \caption{$Q_6$, $q_6$ and $\mathcal{N}$  vs $t-t_x$ for all 6 representative simulations. Here, $Q_6$ is the solid line
    and $q_6$ is the dashed line. $\mathcal{N}$ is shown in the inset.  Note that $D=0.300$ has a final $\mathcal{N}=432$ as opposed to $\mathcal{N} = 444$ for the other cases.  This difference arises because the ideal crystal does not fit exactly into a unit cube resulting in several distinct distortions with different $\mathcal{N}$ all of which are stable.}
    \label{fig:anneal_measure}
\end{figure}

For the purely repulsive potential considered here, particles are not permanently bound to their clusters.  Clusters are not held together by attraction, but are created by the collective field, primarily the repulsion of nearby clusters.  For the soft GEM-$\alpha$ potential the field between neighboring clusters has finite saddle points.  Particles can therefore hop between clusters through thermally activated escape, as observed in thermal cluster crystals~\cite{Moreno2007}. Hopping occurs in both directions, while differences in chemical potential between neighboring clusters, arising from differences in mass or their local environment, can drive a net flow of mass from higher to lower chemical potential. 
In Figure \ref{fig:masspdf}, we show the evolution of the probability density function (PDF) of the cluster masses  during a crystallization event.  At early times, shortly after $\tf$, the distribution is fairly broad with long tails particularly on the side corresponding to smaller clusters, which remains essentially unchanged until $t-\tf = 0.250$, even though the system has lost 10 clusters during this time interval.  At $t-\tf = 0.33$, after the simulation has dropped another 10 clusters, we begin to see a narrowing of the cluster mass PDF.  Then as the free energy slowly relaxes, we see a dramatic narrowing of the PDF.  It is interesting to note that if one examines the mass cluster PDFs for a glass at early times they are nearly identical to the distribution here at early times. However, in the case of a frozen glass, the PDFs remain essentially unchanged over the observation period.

\begin{figure}[h]
    \centering
\includegraphics[width=0.75\textwidth]{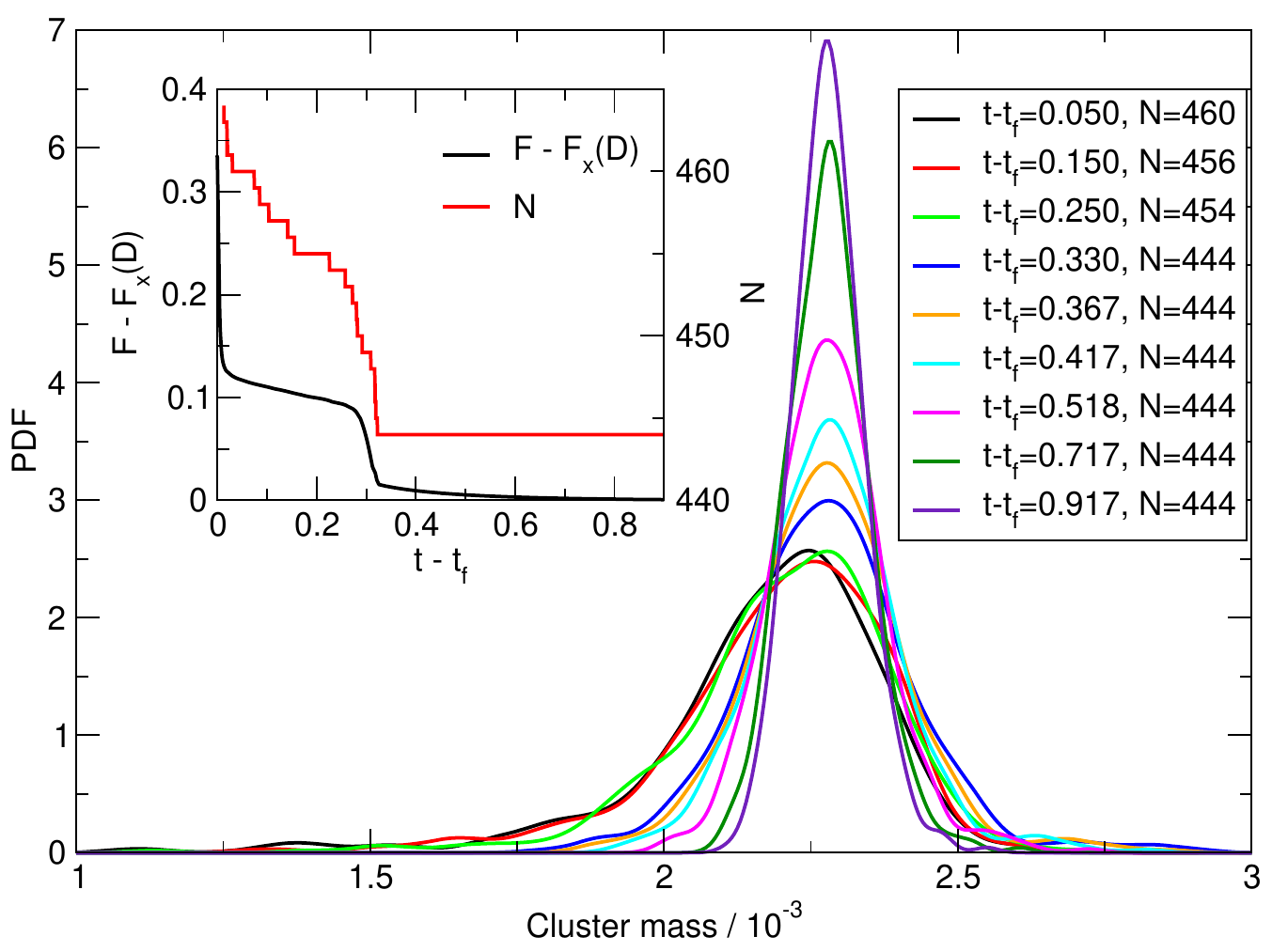}
    \caption{Evolution of PDFs of mass over time as a single crystal forms.}
    \label{fig:masspdf}
\end{figure}

\subsection{Effect of noise}\label{ssec:noise}

 Silvano et al.~\cite{silvano2025impact} show that, in two dimensions, noise can induce cluster formation above the deterministic linear stability threshold $D_c$ of the homogeneous state.  To investigate whether this also occurs in three dimensions, we performed five simulations at $D=0.303$ and one at $D=0.305$. Each of the simulations at $D=0.303$ nucleated clusters around $t=0.27$ and grew as a single grain becoming a crystal. (In a deterministic restart after 1000 steps at $D=0.303$ the perturbation dissipated to zero confirming that 0.303 is above the linear stability limit.) The  simulation at $D=0.305$ showed no indication of nucleation  up to $t=2$.
In 3D we find that noise extends the instability but not by much. (Silvano {\it et al.} do not quantify how far the range is extended.)

Another question regarding the impact of noise is how does it effect the evolution of the system in the linearly unstable regime.  To investigate this, we ran several simulations at $D=0.300$, restarting the dynamics without noise at $t=0.014$, before cluster formation. The deterministic restart significantly delays initial cluster formation from $t=0.16$ with noise to $t=0.26$ without noise. Whether noise is included in the system or not also impacts the final pattern of the simulation. In several cases, both the deterministic and stochastic simulations crystallized but to different crystal orientations.  In one case, the stochastic simulation crystallized while the deterministic simulation did not.  

We also restarted 13 simulations deterministically just after cluster formation. Twelve of the deterministic simulations ended in the same  class as their stochastic counterparts.  Furthermore, in cases where both simulations crystallized, the crystal orientation was the same.  The one exception was a simulation where the stochastic simulation  crystallized fairly late at $t_x-\tf = 0.54$, while the deterministic continuation froze.  These results indicate  that the noise sets the pattern at the formation stage but after formation, stochastic and deterministic dynamics are roughly the same.  The rationale for the similarity is that  after cluster formation, the clusters feel noise of order $\sqrt{2D/(N m_c)}$ where $m_c$ is the mass of the cluster, making it several orders of magnitude less than the noise felt by a single particle. 
This reduction in the noise felt by clusters was discussed by 
Garnier {\it et al.}~\cite{garnier2017consensus} and Gerber {\it et al.}~\cite{gerber2025formation} in the context of coarse-grained cluster dynamics for an attractive potential.  The repulsive case behaves similarly, but the mechanism is different.   As discussed above, in the repulsive case, each cluster is confined by the effective potential created by the repulsion of surrounding clusters. If it were isolated, the cluster would spread out and dissipate.   Since the cluster widths are much smaller than the interaction range of the potential, the effective potential varies smoothly across each cluster, providing a confining force that maintains its shape. Consequently, clusters can be approximately described as collective units.  This coarse-grained behavior is discussed further in the next section.

\subsection{Hysteresis}

In 2D,
Delfau {\it et al.}~\cite{delfau2016pattern} and Silvano {\it et al.}~\cite{silvano2025impact} both observed the formation of hexagonal patterns below a critical diffusion coefficient and that once formed the hexagonal pattern remained stable for diffusion coefficients above that critical diffusion, indicating a subcritical bifurcation and hysteresis.  Here we explore similar  behavior in 3D. In order to obtain a simple characterization of a simulation, we introduce an amplitude order parameter
\[
A = \frac{1}{12} \sum_{\boldsymbol{\kappa} \in G} |\hat{\rho}(\boldsymbol{\kappa})|
\]
where $G$ is the set of 12 wave vectors $\boldsymbol{\kappa}$ with the largest Fourier amplitudes in the shell $8 \leq |\boldsymbol{\kappa}| < 9$, which captures the first-shell Bragg spots of the bcc crystals with \{110\}  plane spacing given by $\Lambda_c$.  We ran simulations starting from a crystal for a range of $D$'s from $0.25$ to $0.6$.  The results, measured in terms of $A$, are shown in Figure \ref{fig:bifur}.  The configuration remains a crystal, with $A$ steadily decreasing as we increase $D$, until we reach $D=0.47$, at which point the crystal melts and $A$  drops to near zero. In the figure, simulations starting from a constant initial field are plotted as dots colored by  their final state.  Simulations that have crystallized lie on the crystal branch, while glasses and polycrystals lie considerably below it.  As expected, the simulations that ended as a glass have lower $A$ values than the polycrystals. (It is worth noting that simulations that met our criteria for structurally frozen could potentially reactive and crystallize, even after a long quiescent period.)
\begin{figure}[h]
    \centering
\includegraphics[width=0.75\textwidth]{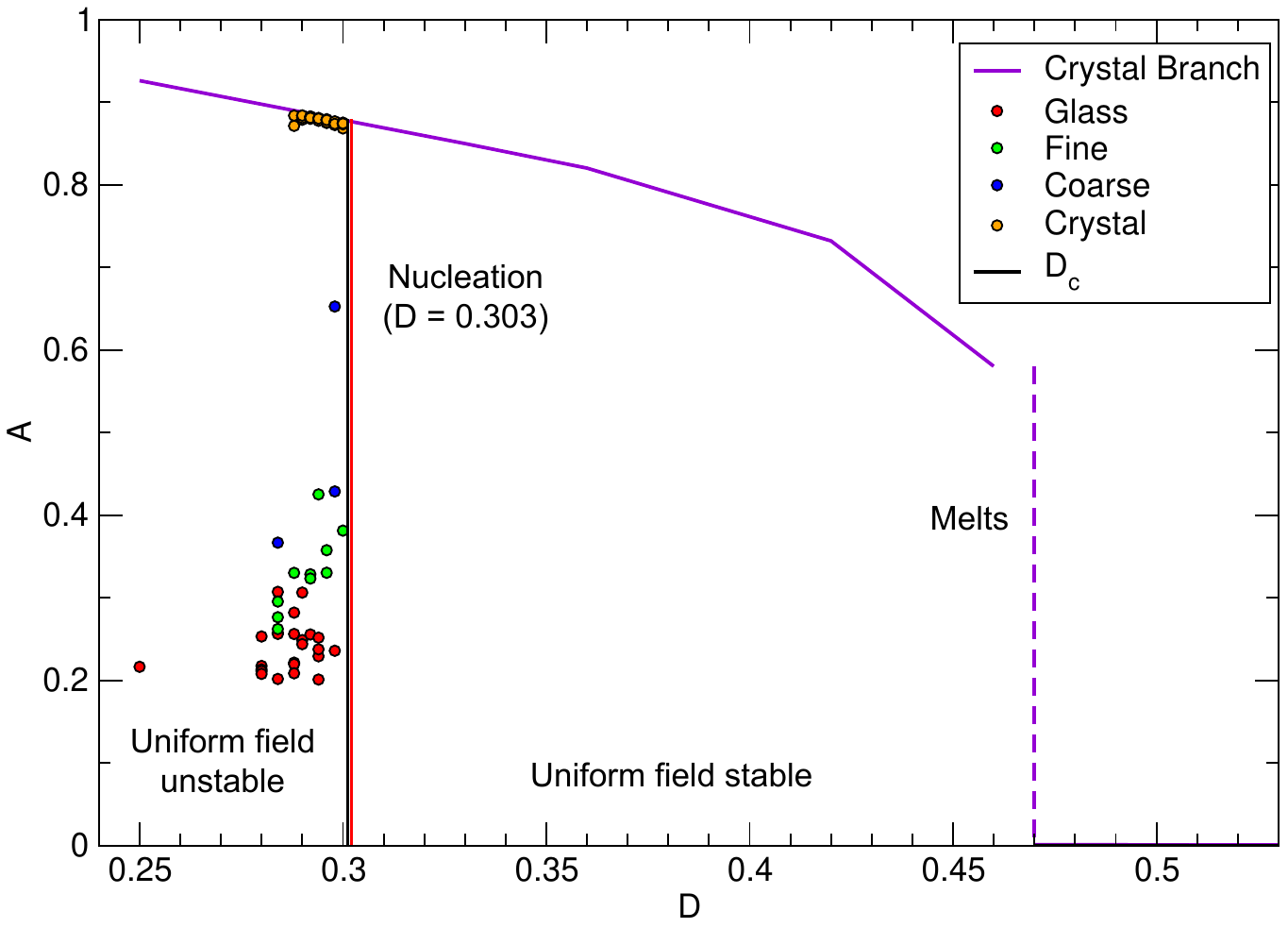}
    \caption{Bifurcation diagram showing behavior as a function of $D$.}
    \label{fig:bifur}
\end{figure}
As a final test of hysteresis type phenomena, we restarted a glass simulation at $D=0.33$ and $D = 0.40$, both of which are above $D_c$. 
In both cases, although the clusters became broader and several clusters were lost, the overall configuration remained highly disordered, with $Q_6 < 0.06$.  These results suggest that metastable glassy states can remain metastable states for $D$ above the linear stability limit for the uniform field.

\section{Coarse-grained model}

As noted above, Garnier {\it et al.}~\cite{garnier2017consensus} and Gerber {\it et al.}~\cite{gerber2025formation} discuss coarse-grained cluster dynamics for an attractive potential.  Our goal here is to develop a similar coarse-grained model except for a repulsive potential. While  the basic framework is similar to the attractive case, the underlying dynamics are fundamentally different because the mechanism of cluster formation is different.  The main idea in the coarse-grained model is to replace each cluster by a single particle carrying the mass of that cluster. (This assumes the clusters are fully formed.)  There are three basic elements to the model:  (a) how to define the initial coarse-grained particles, (b) how those particles move, and (c) how mass is transferred between clusters.

We approximate each cluster by an isotropic  Gaussian, $G$, centered at $\Xcg_j$, with variance matrix $\sigma_j^2 \mathbf{I}$ and mass $m_j$. This gives a  coarse-grained approximation of $\rho$,
\[
\rho(\mathbf x) \equiv \sum_j m_j\,G(\mathbf x;\Xcg_j,\sigma_j^2) \;\;\; .
\]

With this definition of the clusters, we can now derive the cluster dynamics. The interaction between cluster $j$ and $k$ is given by $m_j m_k \Vcg_{jk}(\Xcg_j-\Xcg_k;\sigma_j^2+\sigma_k^2 )$ where
$\Vcg(X,\sigma^2) = (V * G(\cdot \,;0,\sigma^2))(X)$ .  Assuming that the clusters are well-separated, we obtain the approximate coarse-grained free energy
\begin{align}
\Fcg &=D\sum_jm_j\Big[\ln m_j-\tfrac32\ln(2\pi e\sigma_j^2)\Big] \nonumber \\
 &+\tfrac12\sum_jm_j^2\Vcg(0;2\sigma_j^2) \nonumber \\
 &+\sum_{j<k}m_jm_k\Vcg(\Xcg_j - \Xcg_k);\sigma_j^2+\sigma_k^2) \;\;\;.
\end{align}
To specify $\Fcg$, we need to estimate $\sigma_j^2$ for each cluster.  Here we set $\sigma_j^2 = D/\kappa_j$ where $\kappa_j = \frac{1}{3} \nabla^2 \Phi(\Xcg_j)$ with
\begin{equation}
\Phi(\mathbf x)=\sum_lm_l\Vcg(|\mathbf x-X_l|;\sigma_l^2)\;\;\;.
\label{eq:Phi}
\end{equation}
This definition of $\kappa$ is referred to as the cage curvature in glass and colloid physics.  Tests against deterministic Dean-Kawasaki simulations discussed above confirmed that this definition of $\sigma_j^2$ matched the observed structure of clusters. With these definitions, the motion of the cluster particles is given by 
\begin{equation}
    d\Xcg_j = -\frac{1}{m_j}\nabla_{\Xcg_j} \Fcg + \sqrt{\frac{2D}{N m_j}}dB^{cg}_j
    \label{eq:cgmove}
\end{equation}
where the gradient is evaluated with the cluster masses and widths held fixed.

Mass moves between neighboring clusters by single particles escaping over the potential barrier at a saddle point   between them. This mechanism is analogous to thermally activated hopping between sites in cluster crystals~\cite{Moreno2007,Leitold2016}.  We model these transitions using transition-state theory \cite{Eyring1935,Kramers1940,Langer1969,Hanggi1990}.  To utilize this overall framework, we define a coarse-grained chemical potential
\[
\mucg_j = \Phi(\Xcg_j)  +D\Big[\ln m_j-\tfrac32\ln(2\pi\sigma_j^2)\Big]\;\;\;.
\]
Note that this is the chemical potential evaluated pointwise at $\Xcg_j$, rather than  averaged over the cluster. The pointwise definition  is needed for consistency with transition-state theory, which uses pointwise comparisons of $\mucg_j$ with point values at the saddle. 
For clusters $j$ and $k$ that share a Voronoi face, we identify the lowest saddle point, $\mathbf{x}_s$ on a path from $\Xcg_j$ to $\Xcg_k$.  For an index-1 saddle, where the Hessian has eigenvalues $\lambda_1 < 0 < \lambda_2 \leq \lambda_3$, we define
$U_{jk}^s = \Phi(\mathbf{x}_s)$.  
We can then define the baseline exchange flux from $j\rightarrow k$ as
\begin{equation}
 \tilde{J}_{j\to k}=A_{jk}
\,e^{(\mucg_j-U^s_{jk})/D} \;\mathrm{where} \;
A_{jk}=D\sqrt{2\pi D}\,\frac{\sqrt{|\lambda_1|}}{\sqrt{\lambda_2\lambda_3}}
\end{equation} 
where $A_{jk}$ is the Kramers-Langer prefactor.
Comparing to simulation data, we find that the transition-state law with the Kramers–Langer prefactor gets the form of the measured fluxes right; however, the measured fluxes are smaller overall, mainly because the density at saddle points is depleted below its local-equilibrium value. They also fall off faster with barrier height, because low-barrier channels carry relatively more flux.  To account for the observed discrepancy, we introduce a scaling factor 
$ f_s(b_{jk})=0.28\,e^{-0.3(b_{jk}-6)}$ where  $b_{jk} = \frac{\mucg_j - U_{jk}^s}{D}$ and set $J_{j\to k}=f_s(b_{jk}) \tilde{J}_{j\to k}$,
where $f_s$ was calibrated against data. (See Supporting Information for details of the calibration.)
We then model mass exchange between clusters by the Langevin equation
\begin{align}
dm_j&=\sum_{k\in \mathbf{G}(j)}\Big[(J_{k\to j}-J_{j\to k})\,dt \nonumber \\
&+\sqrt{\frac{J_{j\to k} 
+J_{k\to j}}{N}}dW_{jk}\Big] \label{eq:massex} 
\end{align}
where $W_{jk}$ are independent for $j<k$ and $dW_{jk}=-dW_{kj}$ to preserve mass and   where $\mathrm{G}(j)$ denotes the set of clusters sharing a Voronoi face with cluster $j$.

Equations \eqref{eq:cgmove} and \eqref{eq:massex} define the basic coarse-grained model. 
We also impose a minimum cluster mass $m_\mathrm{min}=7\times10^{-5}$. If a cluster's mass falls below this threshold, the cluster is removed and its remaining mass is distributed among its neighbors in proportion to its outgoing fluxes.  We also merge cluster particles that become too close, combining them into a single particle.  
The algorithm also includes two safeguards to handle situations outside the range of transition-state theory, where no activated barrier exists. First, mass exchange is suspended through saddle points that lie less than $0.5D$ above both clusters' chemical potentials, for example, across the gap left by a removed cluster. Second, when a very heavy cluster has no saddle point due to its own contribution to the effective potential, we allow it to transfer mass to its neighbors, imposing a minimum effective barrier to cap the transfer rate.  Neither rule was calibrated to data, and outcomes were insensitive to the specific parameters used to define the rules.  Numerical details for the coarse-grained model are discussed in the Supporting Information.

As a test of the coarse-grained model we started 25 simulations at $\tf+0.1$ using the coarse-grained model and compared the results to Dean-Kawasaki simulations.  For each case, we ran four realizations of the coarse-grained model. Here, the Dean-Kawasaki simulations were labeled by $D$ and their index in the ensemble.
\begin{figure*}[h]
\centering
\includegraphics[width=\textwidth]{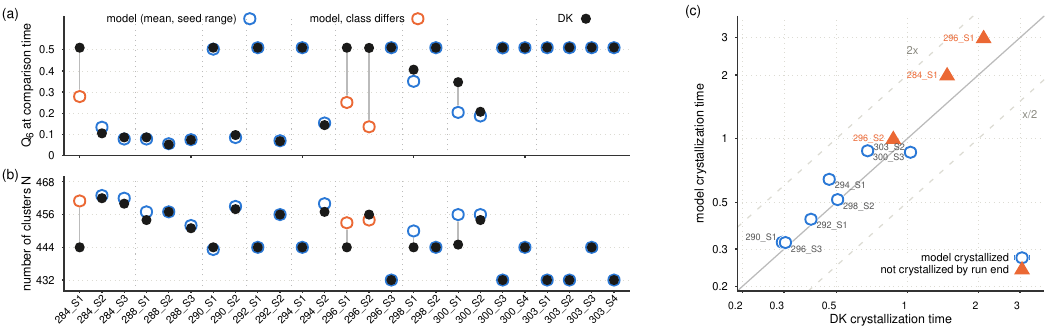}
\caption{Coarse-grained cluster model comparison with Dean-Kawasaki (DK) simulations for 25 cases.  The model started from
the DK configuration at $t_f + 0.1$. (a) Global bond-order parameter $Q_6$ and (b) number of clusters $N$
at the end of the simulation, ordered by $D$ (dotted lines separate the $D$
values).  Stochastic DK runs are filled and mean of the coarse-grained model simulations are open.  Orange indicates 
where the model ends in a different class than DK. $Q_6 = 0.51$ is the perfect bcc crystal, which has
444 (73/74 variant) or 432 (72 variant) clusters; glasses lie below $Q_6 = 0.12$ with 450--468 clusters.
(c) Comparison of the onset the crystallization in the model versus DK for cases where DK crystallized.  Onset is defined as the first frame with $Q_6 > 0.45$. Dashed lines are a factor two either
side of equality. Triangles mark runs where the model had not crystallized by the end of the run plotted at the final time of the model run.}
\label{fig:CG_overview}
\end{figure*}
Of the 25 tests, 22 matched the class from the Dean-Kawasaki simulations at the end of the run.  The runs that did not match were all relatively late time crystallizations. 
Figure \ref{fig:CG_overview} provides an overview of those tests, with the runs that did not match colored in orange. The final values of $Q_6$ and $\mathcal{N}$ agree very well for most of the simulations. However, for 298\_S1 and 300\_S1, which both end as polycrystals, the coarse-grained model is ordering more slowly than the Dean-Kawasaki simulations.  Figure \ref{fig:CG_overview}c compares the crystallization time for the coarse-grained model to the Dean-Kawasaki simulations for all cases that crystallized. The agreement is good for early crystallization but becomes somewhat less accurate for longer crystallization times.

In Figure \ref{fig:CG_traj} we illustrate the temporal evolution of the coarse-grained model compared to Dean-Kawasaki for four cases.  Figure \ref{fig:CG_traj}a shows the typical trajectory for an early time crystallization where the model matches the Dean-Kawasaki simulation well.   Figure \ref{fig:CG_traj}b illustrates a later crystallization where the coarse-grained model lags the Dean--Kawasaki simulation.  Panel c shows the evolution of a fine polycrystal that remains frozen. This is typical of more disordered systems, where the coarse-grained model accurately tracks the evolution.
\begin{figure}[h]
    \centering
\includegraphics[width=0.75\textwidth]{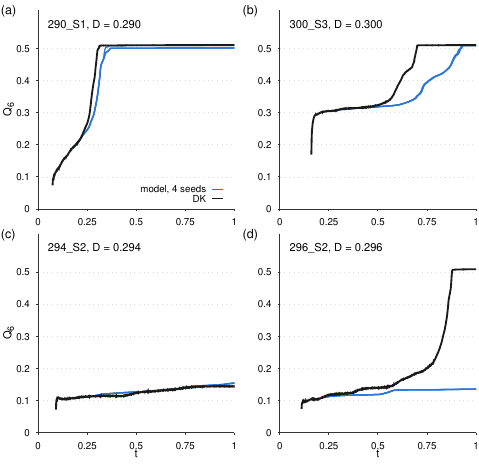}
    \caption{$Q_6(t)$ for four representative cases: cluster model from $t_f + 0.1$, four noise seeds (blue), and
the noisy DK run (black). (a) 290\_S1, $D = 0.290$: fine polycrystal that crystallizes to a 444 cluster crystal. (b) 300\_S3, $D = 0.300$: coarse polycrystal that crystallizes to a 432 cluster crystal. (c) 294\_S2, $D = 0.294$: fine polycrystal that remains frozen. (d) 296\_S2, $D = 0.296$: slow collective crystallization of a fine polycrystal that is missed by the coarse-grained model. SI Movie S2 is an animation showing a side-by-side comparison of the Dean-Kawasaki simulation and the coarse-grained model for 290\_S1.}
    \label{fig:CG_traj}
\end{figure}

The final panel, Fig. \ref{fig:CG_traj}d, shows a case in which the coarse-grained model fails to crystallize. In the Dean–Kawasaki simulation, this 454-cluster fine polycrystal crystallizes in two stages. From $t \approx 0.3$ to 0.8 it evolves slowly, with no clusters created or destroyed, while $Q_6$ rises slowly from 0.12 to 0.24 as mass moves between neighbors; then two pairs of clusters merge, four clusters form in the vacated sites, and the system snaps into a 456-cluster crystal at $t = 0.88$. The coarse-grained model follows the slow evolution at about 70\% of the Dean–Kawasaki rate for 0.3 time units and then stops, with $Q_6$ frozen at 0.14. The difference lies in the chemical potentials. The model cluster’s $\mucg$ depends only on its position, mass and width; mass exchange between clusters can only level their differences.  Here, the standard deviation of $\mucg$ over all of the clusters decays from $1.0D$ to $0.36D$, the exchange dies, and the model is left in an arrested polycrystalline state. In the Dean–Kawasaki simulation the standard deviation falls to $0.5D$ by $t \approx 0.5$ and then rises again, to $1.3D$ as the rearrangement sets in. The likely source is the deformation of grain-boundary clusters, whose longest axis is about 20\% longer than their shortest. 
This suggests a more refined model that allows for anisotropic clusters that can respond to the local environment.

\section{Conclusion and future work}

We have shown that simulations of a weakly interacting particle system with a GEM-3 potential, modeled using a Dean-Kawasaki SPDE have distinctly different behavior in three dimensions than in two. In two dimensions with diffusion coefficient in the linearly unstable regime, the system quickly evolves into a stable hexagonal cluster pattern.  In three dimensions, with comparable diffusion, the system develops an amorphous pattern.  Detailed studies over a range of diffusion coefficients showed initial patterns ranging from glassy to coarse polycrystals with a trend toward more ordered systems at higher $D$. Over time, some configurations remain structurally frozen, while others evolve into single crystals, with the initial arrangement playing an important role in determining the final state.   The system also exhibits hysteresis effects, with the single crystal maintaining its structure well beyond the linear stability limit of a uniform field, characteristic of a subcritical bifurcation. We showed that noise allows the system to nucleate above $D_c$, eventually growing into a single crystal. Finally, we constructed a coarse-grained model where each cluster is represented as a single particle, which is able to accurately match the dynamics of the full Dean-Kawasaki simulations in most cases. Detailed analysis suggests a potential refinement of the coarse-grained model that would improve its performance, particularly near slowly evolving grain boundaries in a polycrystal.

\section*{Acknowledgments}

The work of JBB was supported by the U.S. Department of Energy, Office of Science, Office of Advanced Scientific Computing Research, Applied Mathematics Program under contract No. DE-AC02-05CH11231.
This research used resources of the National Energy Research Scientific Computing Center (NERSC), a Department of Energy User Facility.
The authors used AI models Claude-Fable 5.1 and ChatGPT 6. These tools were used to support the exploration of ideas, improve the clarity and language of the manuscript, and assist with coding. All scientific content, analyses, and results were reviewed and verified by the authors, who take full responsibility for the final manuscript.


\bibliographystyle{plain}   
\bibliography{ref} 

\appendix

\section{Stability analysis for numerical discretization}


Two factors influence the choice of time step in the explicit
discretization: diffusion and the interaction term.
For the standard discrete Laplacian in three dimensions,
the stability restriction associated with explicit diffusion is
\[
2D\Delta t
\left(
\frac{1}{\Delta x^2}
+\frac{1}{\Delta y^2}
+\frac{1}{\Delta z^2}
\right)\leq 1.
\]

When clusters start to form, the interaction term can become
stiff on the diffusive time scale. Linearizing the deterministic
equation around a homogeneous density $\rho_0$ gives the
Fourier-mode growth rates
\[
\lambda_h(\mathbf{k})
=-k_{\mathrm{eff}}^2(\mathbf{k})
\left(D+\rho_0\hat V_h(\mathbf{k})\right),
\]
where $k_{\mathrm{eff}}^2(\mathbf{k})$ is the symbol of the
negative discrete Laplacian and $\hat V_h$ denotes the
Fourier symbol of the discretized interaction kernel.

The positive part of $\hat V_h$ contributes additional
damping and may therefore impose a more restrictive
time-step condition. Motivated by this linearized analysis,
we use the maximum density as a conservative estimate
of the density entering the interaction term and choose
the time step according to
\begin{align*}
\Delta t \Bigg[
&4D\left(
\frac{1}{\Delta x^2}
+\frac{1}{\Delta y^2}
+\frac{1}{\Delta z^2}
\right)\\
&+\rho_{\max}
\max_{\mathbf{k}}
\left(
k_{\mathrm{eff}}^2(\mathbf{k})
[\hat V_h(\mathbf{k})]_+
\right)
\Bigg]\leq 2,
\end{align*}
where $[a]_+=\max(a,0)$ and the maximum is taken
over the wave numbers represented on the grid.

This provides a practical time-step estimate based on
the damping rates of the linearized operator, rather than
a rigorous stability bound for the full nonlinear stochastic
discretization. The simulations presented here use
$\mathrm{CFL}=0.1$, corresponding to a time step ten times
smaller than this estimate.

\section{Diagnostics}

\subsection{Defining and tracking clusters}

We define a cluster to be a maximal connected set of cells where $\rho_{ijk} \geq 5 \bar{\rho}$, where $\bar{\rho}$
is the spatially averaged density.   Connectivity is determined by shared faces, taking periodic boundary conditions into account. (The factor of 5 was chosen to be well above the noise level from the fluctuations; varying this factor made very little change in the results.) For each cluster we define its location to be the $\rho$-weighted circular mean of the cell centers in the cluster.
The clusters are assigned a unique ID.  Clusters are tracked between consecutive frames by maximum mass overlap of their labeled regions, with a nearest-centroid fallback and mass-conservation tests for mergers and splits. Mergers, splits, formations and dissolutions are recorded
so the history of specific clusters can be determined.

\subsection{Computing radial distribution function}\label{appB}

Here, we compute the radial distribution function using the field variable $\rho$ from the Dean-Kawasaki simulations. To more closely follow the approach used in particle-based methods,  we first define
$n_{I} = \rho_I N \delta V$, where $I$ is a multi-index denoting $(i,j)$ in two dimensions and $(i,j,k)$ in three dimensions. The quantity $n_I$  then represents the number of particles in each cell, which can be a fraction here.
We then define
\begin{align*}
G(\bcd) &= \frac{\Ncell}{N(N-1)} \sum_I n_I n_{I+\bcd}  \;\;\mathrm{if} \;\; \bcd \neq 0 \\   
&= \frac{\Ncell}{N(N-1)} \sum_I n_I (n_{I}-1) \;\;\mathrm{if} \;\; \bcd = 0
\end{align*}
where $\bcd$ represents displacements between cells accounting for periodicity, $\Ncell$ is the total number of cells and $N$ is the total number of particles.
Here, $G(\bcd)$ can be computed efficiently with an FFT.
We then average over displacement bins based on  a length scale $|\bcd|$ to define
\[
g(r) = \frac{1}{C_r} \sum_{B_r} G(\bcd),
\]
where $B_r = \{\bcd : r \leq |\ bcd|    <r+\Delta r\}$  
and $C_r = |B_r|$.  Thus, $g(r)$ measures the average distribution of particle pairs  in spherical shells compared to a uniform distribution  of particles. Here, we have set $\Delta r = \Delta x$.
We note that for large $N$, 
\[
G(\bcd) \approx \frac{\langle \rho(\mathbf{x})\,\rho(\mathbf{x+\bcd})\rangle}{\langle \rho \rangle ^2}\;\;,
\]
where $\langle \cdot \rangle$ denotes spatial averaging.

\subsection{Measuring bond structure}\label{appC}

The bond order diagnostics define the geometric relationship between neighboring clusters. 
In 2D, for each cluster $i$, we identify its six nearest neighbors and define
\[
\psi_{6,i} = \frac{1}{6}\sum_{j\in{N}_i} e^{6 i \theta_{ij}},
\]
where ${N}_i$ denotes the set of six nearest neighbors of cluster $i$ and $\theta_{ij}$ is the angle of the vector from cluster $i$ to cluster $j$ relative to the $x$-axis.
We then define
\[
\psi_{6}^\mathrm{loc} = \frac{1}{\mathcal{N}} \sum_i  |\psi_{6,i} | \;\; \mathrm{and} \;\;\psi_{6}^\mathrm{glob}= \left | \frac{1}{\mathcal{N}} \sum_i  \psi_{6,i} \right |
\]
where $\mathcal{N}$ is the total number of clusters. 
Both of these measures equal 1 for a perfect hexagonal lattice and are close to 1 for small random displacements from the lattice positions.  
If $\psi_{6}^\mathrm{glob}$ is considerably smaller than
$\psi_{6}^\mathrm{loc}$, then the clusters exhibit local hexagonal ordering but with different orientations.

In 3D, the main tool we use to examine the bond structure is the Steinhardt-Nelson-Ronchetti \cite{Steinhardt1983} bond-order parameters $q_4$ and $q_6$.  For a given cluster $i$, we identify the set of nearest neighbors, $N_i$ and expand the associated bond directions in spherical harmonics. For cluster $i$,
\[
q_{lm,i} = \frac{1}{|N_i|} \sum_{j \in N_i} Y_{lm}(\vec{r}_{ij}) \;\;\mathrm{for}\;\; m = -l,...,l
\]
where $\vec{r}_{ij}$ is the unit vector in the direction from cluster $i$ to cluster $j$. 
We then define 
\[
q_{l,i} = \left(\frac{4 \pi}{2l+1} \sum_{m=-l}^l |q_{lm,i}|^2\right)^\half \;\;.
\]
The $q_{l,i}$ are used to define local and global averages,
\[
  q_l = \frac{1}{\mathcal{N}} \sum_i q_{l,i} \;\;\mathrm{for} \;\;
     l=4,6
\]
     and 
\[
Q_l = \Bigl(\frac{4\pi}{2l+1}\sum_{m=-l}^l
     \Bigl|\frac{1}{\mathcal{N}}\sum_i q_{lm,i}\Bigr|^2\Bigr)^{1/2} \;\;\mathrm{for} \;\;
     l=4,6 \;\;,
\]
respectively.

The coefficients $q_{lm,i},\;m = -l,...,l$  form a $(2l+1)$-component vector in $\mathbb{C}^m$ that can be normalized to obtain a unit vector $\mathbf{q}_l(i)$ with components
\begin{equation}
\hat q_{lm}(i)=\frac{q_{lm}(i)}{\big(\sum_{m'}|q_{lm'}(i)|^2\big)^{1/2}} \;\;\;.
\label{eq:unit}
\end{equation}
We then define
\begin{equation}
d_l(i,j)  
=\sum_{m=-l}^{l}\hat q_{lm}(i)\,\hat q_{lm}^*(j) = \mathbf{q}_l(i) \cdot \mathbf{q}_l ^*(j)\;, \label{eq:dl}
\end{equation}
which is the cosine of the angle between $\mathbf{q}_l(i)$ and $\mathbf{q}_l(j)$. 
The quantity $d_l(i,j)$, originally developed by ten Wolde {\it et al.}~\cite{tenWold_etal}, measures the coherence between the environment of $i$ and $j$.
The $d_l(i,j)$ can then be averaged over bins to obtain correlations of bond-order vectors as a function of separation
\begin{equation}
g_l(r)=\big\langle d_l(i,j)\big\rangle_{|\mathbf r_{ij}|\in\mathrm{bin}(r)}
, \label{eq:gl}
\end{equation}
where the average is over all pairs $i\ne j$ whose separation lies in bins defined by  a range of $r$ values, computed with minimum-image distances in periodic systems.  Here we specify the bins to be $[r-0.02,r+0.02)$. We can then define an intermediate-range, bond-orientation correlation $\bar{g}_6$ by averaging $g_6(r)$ over bins with separation sufficiently large that they preclude the 14 nearest neighbors. Specifically,
\[
\bar{g}_6 =\frac{1}{6} \sum_{r = 0.26, 0.30,...,0.46} g_6(r)\;\;\;.
\]

\subsection{Defining grains}

A grain is a contiguous region of clusters with a single crystal orientation. 
Grains are determined by a greedy algorithm in three steps.  First, for each cluster we 
let $N_i$ be the 14 nearest neighbors of $i$.  We consider
$i$ and $j\in N_i$ to be bonded if $d_6(i,j) > 0.5$.  A cluster is considered crystalline if at least 6 of its neighbors in $N_i$ are bonded.
Once we have identified the crystalline clusters, for each crystalline $i$,
we compute the average of $\mathbf{q}_6$ defined by Eq. [\ref{eq:unit}] over the cluster and its neighbors by first computing
\begin{equation*}
\tilde{\mathbf{q}}_{6}(i)=\frac{1}{1+|N_i|}\sum_{k\in\{i\}\cup N_i}\mathbf{q}_{6}(k),
\end{equation*}
and then rescaling $\tilde{\mathbf{q}}_{6}$ to define a new unit vector $\bar{\mathbf{q}}_{6}$ for the grain as suggested by Lechner and Dellago~\cite{Lechner2008}.

A greedy algorithm is then used to grow the grains one at a time. We seed a new grain from the crystalline cluster with the most bonds and initialize its mean orientation vector, $\mathbf{Q}$ as $\bar{\mathbf{q}}_{6}$ for that cluster. Each neighbor, $j$, joins the crystal if it is
crystalline, unassigned and
\[
\frac{\mathbf{Q}}{|\mathbf{Q}|} \cdot \bar{\mathbf{q}}_{6}^*(j) > 0.7\;\;\;.
\]
If cluster $j$ joins the grain we update $\mathbf{Q}\leftarrow \mathbf{Q}+\bar{\mathbf{q}}_6(j)$.  Neighbors of the newly added point are then considered until no more can join.  After that the next seed is taken and the algorithm proceeds until every crystalline center is assigned to a grain.
Grains can be ordered by the number of clusters they contain from largest to smallest and we define $|\mathcal{G}_k|$ to be
the number of clusters in the $k^\mathrm{th}$ largest grain divided by the total number of clusters.  With this definition $|\mathcal{G}_1| = 1$ for a single crystal.

\subsection{Adaptive common neighbor analysis}

Common neighbor analysis (CNA) classifies local structure by the topology of the bond network rather than by bond angles \cite{BlaistenBarojas1985,Honeycutt1987,Faken1994}. 
For cluster $i$ and each neighbor $j$, three integers are computed:
\begin{enumerate}
\item $n_{\text{cn}}$, the number of common neighbors of $i$ and $j$;
\item $n_{\text{b}}$, the number of bonds among those common neighbors;
\item $n_{\text{lcb}}$, the number of bonds in the longest chain formed by those bonds, where two bonds are connected if they share a cluster.
\end{enumerate}
The set of triplets $(n_{\text{cn}},n_{\text{b}},n_{\text{lcb}})$ over all bonds of $i$ is compared with ideal signatures (Table~\ref{tab:cna}). A cluster whose signature does not match exactly is labeled ``other.''

\begin{table}[h]
\centering
\renewcommand{\arraystretch}{1.2}
\begin{tabular}{lcl}
\toprule
Structure & Neighbors & Signature\\
\midrule
fcc & 12 & $12\times(4,2,1)$\\
hcp & 12 & $6\times(4,2,1)+6\times(4,2,2)$\\
bcc & 14 & $8\times(6,6,6)+6\times(4,4,4)$\\
icosahedral & 12 & $12\times(5,5,5)$\\
\bottomrule
\end{tabular}
\caption{CNA signatures of ideal structures.}
\label{tab:cna}
\end{table}

Conventional CNA requires a global cutoff radius, which fails when the density varies or the lattice is strained. Stukowski~\cite{Stukowski2012} introduced adaptive CNA (a-CNA), which computes a cutoff for each cluster from its own nearest-neighbor distances $r_1\le r_2\le\cdots$. For fcc, hcp and icosahedral environments,
\begin{equation*}
l^{\text{fcc}}=\frac{1}{12}\sum_{j=1}^{12}r_j,\qquad r_{\text{c}}^{\text{fcc}}=\frac{1+\sqrt2}{2}\,l^{\text{fcc}},
\end{equation*}
and for bcc,
\begin{equation*}
l^{\text{bcc}}=\frac{1}{14}\Big(\frac{2}{\sqrt3}\sum_{j=1}^{8}r_j+\sum_{j=9}^{14}r_j\Big),\qquad r_{\text{c}}^{\text{bcc}}=\frac{1+\sqrt2}{2}\,l^{\text{bcc}}.
\end{equation*}
 These factors are chosen so that, for ideal lattice
structures, the cutoff lies halfway between the first
and second neighbor shells for fcc and hcp, and between
the second and third neighbor shells for bcc.

Using the 12 nearest neighbors and $r_{\text{c}}^{\text{fcc}}$, we first test for the fcc, hcp and icosahedral signatures. If none matches, we use the 14 nearest neighbors and $r_{\text{c}}^{\text{bcc}}$ and test for the bcc signature. If the bcc test also fails we label the particle ``other''. 
This is a fairly rigorous test.  For a bcc lattice with 10\% displacement noise, only 4--13\% of the clusters are classified as bcc.

\subsection{Structure Factor Concentration}

The structure factor concentration (SFC) is the fraction of structure-factor intensity carried by its 12 brightest Fourier modes in the shell with the highest mean value of S(k).   A single bcc crystal concentrates the intensity into the 12 $\langle110\rangle$ Bragg spots of its first reciprocal-lattice shell, giving a share near 1; a polycrystal of $G$ comparable grains gives roughly $1/G$; and an amorphous packing, which scatters as speckles over the whole shell, gives about 0.1 in the setting considered here, which is close to the speckle baseline of about 0.07 expected for a disordered structure. The SFC provides a stringent test   that formation of a single crystal is complete.

\subsection{Analysis pipeline}

The simulation data is processed to identify the clusters and record for each cluster, $j$, at periodic intervals (typically every 2000 time steps) its mass, location, radius of gyration, peak density, number of cells, $q_{4,j}$ and $q_{6,j}$. The cluster data can be used to compute a-CNA labels and $\bar{\mathbf{q}}_{6}(j)$. 
The bond order parameters, $q_4$, $q_6$, $Q_4$, $Q_6$ and SFC, the total number of clusters, $\mathcal{N}$, the radial distribution function, the free energy and the full 3D structure factor are also computed periodically.

\section{Numerical details of coarse-grained model}

\commentout{
The coarse-grained model maps a Dean-Kawasaki solution onto a coarse-grained representation where each cluster is represented as a particle.  We derive a coarse-grained Langevin equation describe the motion of the particles and an equation based on transition state theory\cite{Eyring1935,Kramers1940,Langer1969,Hanggi1990} to describe mass exchange between particles.
There are three basic elements to the model:  (a) how to define the initial coarse-grained particles, (b) how those particles move, and (c) how mass is transferred between cllusters. In addition to these major elements, we need to incorporate models for merging clusters that become sufficiently close, removing clusters that become to small and dealing with degeneracies when transition state theory is not applicable.

With this definition of the clusters, we can not define the cluster dynamics. The interaction between cluster $j$ and $k$ is given by $m_j m_k \Vcg_{jk}(\Xcg_j-\Xcg_k;\sigma_j^2+\sigma_k^2 )$ where
$\Vcg(X,\sigma^2) = V(X) * G(X \,;0,\sigma^2)$.  Assuming clusters are well-separated, we can then define a coarse-grain free energy
\begin{align}
\Fcg &=D\sum_jm_j\Big[\ln m_j-\tfrac32\ln(2\pi e\sigma_j^2)\Big] \nonumber \\
 &+\tfrac12\sum_jm_j^2\Vcg(0;2\sigma_j^2) \nonumber \\
 &+\sum_{j<k}m_jm_k\Vcg(\Xcg_j - \Xcg_k);\sigma_j^2+\sigma_k^2) \;\;\;.
\end{align}
}

\subsection{Defining coarse-grained representation}

The first step in the coarse-grained model is to map the Dean-Kawasaki solution onto the cluster particles. 
We approximate each cluster as an isotropic Gaussian, $G$, centered at $\Xcg_j$ with covariance matrix
$\sigma_j^2\mathbf I$ and scaled by the cluster mass $m_j$. 
This specifies a coarse-grained approximation of $\rho$,
\[
\rhocg(\mathbf x) \equiv \sum_j m_j\,G(\mathbf x;\Xcg_j,\sigma_j^2) \qquad .
\]
Here, the definition of cluster mass used in the diagnostics considered above is not appropriate.  It does not include mass on the flanks of the cluster, which would make initialization fail to conserve mass. Instead, we construct the Voronoi tesselation of the cluster centers, taking
periodic boundary conditions into account, and define the
cluster mass to be the mass within the Voronoi cell.

\subsection{Evaluating coarse-grained potential}
The second numerical issue is how to compute $\Vcg(\mathbf{x};\sigma^2)$.  $\Vcg$ is defined to be
\[
\Vcg(\mathbf{x};\sigma^2)=\int_{\mathbb R^3}V(|\mathbf x-\mathbf y|)\,G(\mathbf y;0,\sigma^2)\,d\mathbf y,\;\; \mathrm{where} \;\; G(\mathbf y;0,\sigma^2)=\frac{e^{-|\mathbf y|^2/2\sigma^2}}{(2\pi \sigma^2)^{3/2}}\;\; \mathrm{and} \;\;
V(\mathbf{x}) = \varepsilon\,e^{-(|\mathbf{x}|/R)^3}.
\]
After the change of variables $\mathbf z=\mathbf x-\mathbf y$,
we introduce spherical coordinates with $r=|\mathbf x|$,
$r'=|\mathbf z|$, and $\theta$ denoting the angle between
$\mathbf x$ and $\mathbf z$. The integral then becomes
\[
\Vcg(r;\sigma^2)=\frac{1}{(2\pi \sigma^2)^{3/2}}\int_0^\infty r'^2\,V(r')\left[\int_0^{2\pi}\!\!\int_0^\pi e^{-(r^2+r'^2-2rr'\cos\theta)/2\sigma^2}\sin\theta\,d\theta\,d\varphi\right]dr' .
\]
The angular integral can be done analytically to obtain
\begin{equation}
\Vcg(r;\sigma^2)=\frac{1}{r\,\sigma\sqrt{2\pi}}\int_0^\infty r'\,V(r')\Big[e^{-(r-r')^2/2\sigma^2}-e^{-(r+r')^2/2\sigma^2}\Big]dr' .
\label{eq:integral}
\end{equation}
Here, $\Vcg(0,\sigma^2)$ is evaluated using the analytic limit.
Although this is only a one dimensional integral, evaluating it as needed in the algorithm would be prohibitively expensive.
Instead we pre-compute the integral numerically at each point of a 
$701 \times 112 $ $(r,\sigma)$ grid.  The $r$-direction is uniform with $r_i = i\,\Delta r$, $\Delta r = 5\times10^{-4}$, $r \le 0.35$.  In the $\sigma$-direction we use a uniform grid in
$\ln \sigma^2$ between $\sigma^2 = 5\times10^{-6}$ and $6\times10^{-3}$ ($\Delta \ln \sigma^2 = 0.064$). 
For each $\sigma$ the integral
is computed using the trapezoidal rule on the uniform grid $r' = 0, h, 2h, \ldots$ with
$h = \min(\sigma/8,\ 2.5\times10^{-4})$ so there are at least eight nodes per standard deviation of the each Gaussian.
The upper limit for the integrals is set to 0.5, beyond which $V$ is numerically negligible.
The two derivatives,
$\partial_r \Vcg$ and $\partial_{\sigma^2} \Vcg$, are computed by differentiating the Gaussians analytically and performing the same quadrature.  The potential and its two derivatives at the grid points are stored in a table.  The potential and its derivatives can then evaluated using cubic Hermite  interpolation.
Using the table to compute $\Vcg$ and $\partial_r \Vcg$ we can evaluate the forces moving the clusters and evaluate the chemical potential $\mucg_j$ at each cluster center. 

\subsection{Estimating cluster variances}
We also need to estimate $\sigma_j^2$ for each cluster.  Here we define $\sigma_j^2 = D/\kappa_j$, where $\kappa_j = \frac{1}{3} \nabla^2 \Phi(\Xcg_j)$ with
\begin{equation}
\Phi(\mathbf x)=\sum_l m_l\Vcg(|\mathbf x-\Xcg_l|;\sigma_l^2) \;\;\;.
\label{eq:PhiSI}
\end{equation}
To evaluate $\nabla^2 \Phi(\Xcg_j)$, for each term we transform to spherical coordinates with $\mathbf{r}  = \mathbf{x}-\Xcg_l$ and observe that from the definition of $\Vcg$ in Eq. [\ref{eq:integral}] 
\begin{equation}
    V^{cg\prime\prime} + \frac2rV^{cg\prime} = 2\,\partial_{\sigma^2}\Vcg \;\;,
    \label{eq:gauss}
\end{equation}
where the right-hand side can be evaluated directly
from the table.
From this relation we then have that 
\[
\nabla^2 \Phi(\mathbf x)= 2 \sum_lm_l \partial_{\sigma_l^2}\Vcg(|\mathbf x-\Xcg_l|;\sigma_l^2) \;\;\;.
\]

The $\sigma_j$'s are coupled, so their computation requires an iterative procedure.  At the initialization of the coarse-grained model, we obtain an initial estimate of the $\sigma_j$'s from the Dean--Kawasaki solution.  We then use a Picard iteration to update the $\sigma_j$'s simultaneously.  In practice, the Picard iteration converges rapidly,
and only 1--2 iterations are needed.

\subsection{Computing mass exchange between clusters}
To evaluate the mass exchange we need to find saddle points of
\[
\Phi(\mathbf x)=\sum_l m_l\,\Vcg\big(r_l;\sigma_l^2\big),\qquad \mathbf r_l=\mathbf x-\Xcg_l ,\quad r_l=|\mathbf r_l|,\quad \hat{\mathbf r}_l=\mathbf r_l/r_l ,
\]
on paths between clusters that share a Voronoi face, accounting for periodicity.
Here the sum includes only clusters within the interaction cutoff, about $2.5R$ plus a few widths.
To find the saddle between $\Xcg_j$ and $\Xcg_k$ we first look along the line segment from  $\Xcg_j$ to $\Xcg_k$ and
find the point where $\Phi$ is maximized.  We then use that as a starting point for Newton's method to solve
$\nabla \Phi(\mathbf{x}) = 0$ to find $\mathbf{x}_s$. 

In order to classify the saddle point, we need to compute the Hessian of $\Phi$.
Since $\Vcg$ is a function of $r$ alone, the Hessian can be written as
\[
\nabla\nabla\Vcg=V^{cg\prime\prime}(r)\,\hat{\mathbf r}\hat{\mathbf r}^{\!\top}+\frac{V^{cg\prime}(r)}{r}\big(\mathbf I-\hat{\mathbf r}\hat{\mathbf r}^{\!\top}\big),
\]
where $V^{cg\prime} = \partial_r\Vcg$ comes directly from the table. 
We again use the relation in Eq. [\ref{eq:gauss}] to compute 
the Hessian by summing over clusters
\begin{equation}
H(\mathbf x)=\sum_l m_l\Big[2\,\partial_{\sigma_l^2}\Vcg\,\hat{\mathbf r}_l\hat{\mathbf r}_l^{\!\top}+\frac{V^{cg\prime}(r_l)}{r_l}\big(\mathbf I-3 \hat{\mathbf r}_l\hat{\mathbf r}_l^{\!\top}\big)\Big].
\label{eq:Hess}
\end{equation}
We only consider index-1 saddle points in mass exchange.  To classify the critical point we compute
eigenvalues and eigenvectors of the Hessian. Index-1 saddle points have 1 negative and 2 positive eigenvalues. We also
check orientation to verify that the eigenvector corresponding to the negative eigenvalue points roughly along $\Xcg_k - \Xcg_j$, confirming that the saddle separates these clusters rather than some other pair and check to make sure the saddle is in
the union of their Voronoi cells. For efficiency, we only recompute saddle points every 5 steps.  Also for existing channels we use the previous saddle point for that trajectory to start Newton's method.  Clusters move very slowly so saddle points do not change very quickly.  We only need the initial line segment search for initialization and for new channels that occur after mergers or when neighbors change.

In formulating mass exchange, special treatment is needed for clusters that get too close to another cluster or become too small.  Clusters $i,j$ are merged if $r_{ij}<\tfrac12(\sigma_i+\sigma_j)$, or if $r_{ij}<0.08$ (about 0.55 cage distances) and if no barrier separates them; i.e., there is no index-1 saddle between them, or the saddle is less than $0.5D$ above $\max(\mu_i,\mu_j)$. The merged cluster sits at the mass-weighted center with the combined second moment.
A cluster dissolves if $m_j<m_{\min}=7\times10^{-5}$, the mass at which
 a Gaussian with standard deviation 0.0098 falls below the Dean--Kawasaki detection threshold of five times the mean density, or if $\sigma_j>0.35\,r_{\min,j}$, where $r_{\min}$ is the distance to the nearest cluster. Its mass goes to neighboring clusters that share a Voronoi face in proportion to its outgoing fluxes.

The exchange law $J = f_sA\,e^{(\mu_j - U^s)/D}$ describes activated escape, which assumes an energy barrier sufficiently large compared with $D$. There are two situations in which this breaks down. When a cluster dissolves, it leaves an empty region. The saddles between its former neighbors then pass through that region, where its repulsion is gone, and $\Phi$ at the saddle can sit at or below the neighbors’ chemical potentials. The exponential factor then reaches or exceeds 1, and the formula can substantially overestimate the physical fluxes. In reality, mass doesn’t pour through the hole: in Dean--Kawasaki simulations the neighbors move into the gap while the remnant drains, closing it. The model can’t close the gap as quickly because cluster positions drift slowly. To prevent a nonphysical flux, we introduce a numerical
criterion whereby a channel is switched off if
\[
U^s_{jk}<\max(\mu_j,\mu_k)+0.5D \;\;\;.
\]
The exchange law also needs an index-1 saddle between two clusters. Around a very heavy cluster, typically one built by a chain of absorptions, the cluster’s own repulsive peak can dominate the field so strongly that saddle searches around it find maxima instead of passes. The cluster then has no accepted channels, so the model freezes its mass, even though physically a cluster that is overfilled should spread immediately.
To address this scenario, for each neighbor pair $j,k$ without an active channel, we first compute 
\[
U^\mathrm{seg} = \max_{\alpha = 0.25,0.3125,.375,\dots,0.75 } \Phi(\alpha \Xcg_j +(1-\alpha) \Xcg_k)\;\;.
\]
Then, if 
\[
\max({\mu_j,\mu_k}) >  U^\mathrm{seg} - b_\mathrm{min} D
\]
the flux from the heavier cluster is set to the rate of a channel whose barrier is at the floor value $b_{\min} = 0.5$:
\[
J=f_s(b_{\min})\,A_0\,e^{-b_{\min}},
\]
where $A_0$ is the median Kramers--Langer prefactor over the currently active saddles.
In addition, to keep cluster masses positive under explicit time stepping, the mass transferred between any pair in one step is limited to 20\% of the smaller mass.  
This limiter is never activated during ordinary mass exchange and acts only on rare transfers with very low barriers near absorptions and spills.

\section{Validation and calibration of coarse-grained model}

We tested several aspects of the model directly against Dean-Kawasaki data.  For calibration, we consider a small set of deterministic continuation runs where different terms in the Dean-Kawasaki equation could be reliably measured.  The free energy $\Fcg$ matches $\mathcal{F}$ to within  4-6\%.  The estimated values of $\sigma_j$ were within approximately 1\% of the measured values. We also checked that $\mucg$ was flat within
the core of the cluster and the barrier heights range from 4-6.5$D$, which supports the use of Kramers' model.

\commentout{
One aspect of the model required calibration.  The measured flux from the Dean-Kawasaki simulation for $D$ near $D_c$ was 0.28 times the predicted flux.  A separate measurement of the density at each saddle was compared with what local equilibrium predicts by extrapolating the Boltzmann factor, $e^{-\Phi(x)/D}$, from the cluster core. The measured density is lower by a factor of 0.27. This suggests that the correction $f_s$ results from the saddle depletion. The transition-state model holds with its standard prefactor reduced by the extent to which the saddle density is below local equilibrium.
Additional tests over a broader range of $D$ showed that the ratio of the measured flux to the Kramers' flux depends on the barrier height.
An initial estimate of $\gamma = 0.3$ was obtained by linear regression on
\[
\ln \left(\frac{J_{j\rightarrow k}^{\mathrm{meas}}}{0.28 A_{jk}e^{-b}}\right)
\]
for a deterministic continuation at $D=0.300$ that crystallized \ADj{I dont understand does that then leads to the correction... not sure what corresponding to means here} corresponding to
\[
f_s(b) = 0.28 e^{-\gamma (b-6)}\;\;.
\]
This value of $\gamma$ was tested on deterministic continuations for two lower values of $D$, 0.290 and 0.292, and correctly predicted crystallization.  A scan was then run for a range of $\gamma$'s  \ADj{same as a above I dont know if it is $\gamma$ ?} on 5 noisy simulations that crystallized over a range of times from 0.29 to 2.10.  Crystallization was only predicted for $\gamma$ between 0.3 and 0.4.  Thus, we set
$\gamma = 0.3$, obtained from the initial linear regression, for the coarse-grained model.
}

One aspect of the model required calibration. For $D$ near $D_c$, the median
ratio of the measured flux in the Dean--Kawasaki simulations to the
transition-state prediction is about 0.28 (0.21--0.29 across runs). A separate
measurement points to the origin of this reduction: the density at the saddles
is lower, by a factor of 0.27, than local equilibrium predicts by extrapolating
the Boltzmann factor $e^{-\Phi(\mathbf x)/D}$ from the cluster core. The
reduction of the flux is therefore comparable to the depletion of the saddle
density below local equilibrium, which arises because mass is flowing through
the saddle region. The correction factor shows no dependence on $D$ over the
range studied, but pooling pairs from several simulations shows that it depends
on the barrier height, with low-barrier channels carrying relatively more flux.

We model this dependence as $f_s(b)=f_0\,e^{-\gamma(b-b_0)}$. For each
neighbor pair we form the ratio of the measured flux to the transition-state
flux without correction,
\[
R_{jk}=\frac{J^{\mathrm{meas}}_{j\rightarrow k}}{A_{jk}\,e^{-b_{jk}}},
\]
using donor-directed pairs with $|\mu_j-\mu_k|>1.5D$, for which the backward
flux is negligible and the measured net flux is the forward flux. Then
\[
\ln R_{jk}=\ln f_0-\gamma\,(b_{jk}-b_0),
\]
so a linear regression of $\ln R_{jk}$ on $b_{jk}$ gives $\gamma$ as minus the
slope and $f_0$ as the ratio at the reference barrier $b_0=6$. Because $b_0$
lies close to the median barrier, $f_0$ is nearly independent of $\gamma$, and
the fit reproduces the constant-factor value, $f_0=0.28$. The slope is less
well determined. For a deterministic continuation at $D=0.300$ that
crystallizes, the regression gives $\gamma=0.3$; fits on individual
simulations give values from 0.08 to 0.48, depending on the state, and a fit
on all pairs pooled from twelve calibration runs gives $\gamma=0.13$. The
flux data therefore constrain the barrier dependence only to a range.

Within that range, $\gamma$ affects whether the model reproduces
crystallization, so we tested it against full simulations. With $\gamma=0.3$,
the model correctly predicts crystallization in deterministic continuations at
$D=0.290$ and $0.292$, which were not used in the fit. A scan over $\gamma$ on
five noisy simulations that crystallize at times from 0.29 to 2.10 reproduced
crystallization in all five only for $0.3\le\gamma\le0.4$; smaller values,
including the pooled estimate, leave the slower cases uncrystallized. We
therefore use
\[
f_s(b)=0.28\,e^{-0.3\,(b-6)},
\]
the value from the initial regression, which lies within the range allowed by
the flux data and is the smallest value that reproduces crystallization in all
the test cases. The barrier dependence is thus constrained by the measured
fluxes and selected within that range by comparison with the full
simulations.

\end{document}